\pdfoutput=1
\documentclass[10pt,cameraready]{ieeeconf}
\usepackage[T1]{fontenc}
\usepackage[pass]{geometry}
\usepackage{booktabs}
\usepackage{array}
\usepackage{multirow}
\usepackage{tabularx}
\usepackage{amsmath}
\usepackage{enumitem}
\usepackage[capitalize,nameinlink]{cleveref}
\usepackage{float}\floatstyle{plaintop}\restylefloat{table}
\newif\ifarxiv %
\newcommand{\papertitle}{File Invariance: A False-Positive Audit of AI-Music Detectors}

\newcommand{\n}[2]{#1\,/\,#2}


\graphicspath{{figures/}}
\setlist{itemsep=1pt,topsep=2pt,leftmargin=1.2em}
\arxivtrue

\newcommand{\tcap}[2]{\refstepcounter{table}\label{#1}{\small Table~\thetable: #2\par}\vspace{5pt}}
\newcommand{\tcapcont}{{\small Table~\thetable\ (continued).\par}\vspace{5pt}}
\newcommand{\fcap}[2]{\par\vspace{5pt}\refstepcounter{figure}\label{#1}{\small Fig.~\thefigure: #2\par}}
\newcommand{\keepnext}{\par\nobreak\vskip 4pt\nobreak}
\newcommand{\blocksep}{\addvspace{14pt plus 5pt minus 3pt}}
\title{\papertitle}
\addauthor{Runbao Du}{1}
\addaffiliation{1}{University of Chicago}
\addemail{1}{runbao@uchicago.edu}
\thanks{Preprint. Under review.}
\begin{document}
\maketitle
\begin{abstract}
As AI-generated music becomes more prevalent, detectors become more necessary for platforms to label it.
These detectors have large ethical implications, as 
every false positive accuses a human musician of using AI.
We explore what causes detectors to flag human music. We tested 21 detector models on human-made music, changing one property of a recording at a time and keeping the music the same.
We found that the length or the format of a file changed the flag rate of 13 models by more than 10 points.
Models that pad short inputs with zeros flagged 63\% to 97\% of 30\,s human excerpts, compared to 2\% to 31\% when the excerpt was repeated.
In benchmarks where short songs are AI-generated and human songs are long, padding inflates the reported detection rates.
We conclude that detection can depend on the file itself, raising concerns about how detectors are benchmarked and deployed.

\end{abstract}

\section{Introduction}
\label{sec:intro}

With AI-music generation becoming more polished and mature than ever, detectors of AI-generated music are also rising up, reporting near-perfect accuracy on their own test sets \cite{rahman2025sonics,afchar2025fourier,batra2025clam,han2026sofia}.
Streaming platforms now run such detectors on every uploaded track. Deezer, for instance, reported in 2026 that 44\% of its roughly 170,000 daily uploads were AI-generated \cite{deezer2026ai}, so tens of thousands of human tracks pass a detector every day.
The risk of falsely accusing a song made by a human as AI-generated, therefore, becomes relatively high. For a musician, the measure that matters most is therefore the false-positive rate, the share of human tracks that a detector labels as AI-generated, as every false positive is a false accusation.
\looseness=-1

Benchmark papers rarely measure false positives outside their own data, where tracks may differ in terms of sources, format, and length compared to the data they used. 
When a detector flags such a track, it remains unclear whether it is being triggered by some aspects of the music or by the file that carries it.

We therefore investigated (1) which property of a human track causes a false accusation, (2) through which mechanism it does so, and (3) what this implies for the benchmarks on which detectors are compared.
We answered these questions empirically across 21 detector models from eight published systems: 18 models that their authors released, and three that we trained ourselves from the published training procedure because no trained model was available.
We scored 14,728 tracks, at whose core are 8,624 human tracks released in 2021 or earlier, before text-to-song services, so we can guarantee their authenticity as human-made music. 
We ran each model with its released code and decision threshold, and we say that a model \emph{flags} a track when it labels the track as AI-generated.
We changed one property of the same recordings at a time and held the music itself fixed, so that a change in the verdict could be attributed to that property.
\looseness=-1

In summary, we make the following contributions.

\begin{itemize}
  \item We isolate causes of false positives with paired tests, in which we discovered that the length or the format of a file alone changed the flag rate of 13 of the 21 models by more than 10 points.
  \item We trace the two effects to two different causes: an input that the models never saw in training (padding), and a shortcut that they learned from their training data (format).
  \item We show that a benchmark can reward a detector for reacting to the length or format of a file if its AI songs differ from its human songs in that property, hence demonstrating that such a benchmark is inflated.
  \item We show that both effects can be removed, and we derive recommendations for scoring and benchmarking detectors.
\end{itemize}

\section{Related work}
\label{sec:related}

Afchar et al.\ showed that a linear model on the average spectrum of a track, a ``fakeprint'', detects generated music \cite{afchar2025fourier}, and Dugelay et al.\ \cite{dugelay2026robust} later released more robust models of this kind.
SONICS \cite{rahman2025sonics} introduced a large benchmark together with the SpecTTTra models, with CLAM \cite{batra2025clam}, SOFIA \cite{han2026sofia}, BAMM \cite{lopezayala2026bamm} and MusicDET \cite{han2026musicdet} following.
Cros Vila et al.\ \cite{crosvila2025arms} found that a commercial detector can be fooled by resampling the audio to 22.05\,kHz, and argue that the experimental design behind such results needs careful consideration.
\looseness=-1

More closely related to our work, a few studies have examined released detectors on music from outside their benchmarks.
Oh \cite{oh2026artifactnet} scored released SpecTTTra and CLAM models on 479 real recordings and found false-positive rates as high as 27\% and 86\%; the CLAM rate falls to about 6\% when recordings are scored in batches of 16, because the last layers of the released CLAM model let the recordings of a batch influence one another.
Sroka et al.\ \cite{sroka2025augmentations} found that light changes to the audio lower the accuracy of SpecTTTra.
Similarly, Du et al.\ \cite{du2026incrementdet} note that a SpecTTTra model flags human tracks that are cut to 10\,s and padded with zeros, and that the length of a track alone can be an indicator to detectors.
While these prior studies show that false positives occur, we uniquely isolate their causes with paired controls across systems, examine how each arises, and follow it into benchmark results.
\looseness=-1

Prior work has also found that a classifier exploits any feature that separates the two groups of its training data \cite{geirhos2020shortcut,sturm2014horse}.
M\"uller et al.\ \cite{muller2021silence} showed this for the duration of silence: in the ASVspoof speech data, real recordings have longer silences than synthetic ones, and detectors trained on these data rely heavily on the duration of the silence.
Detectors of generated images likewise learn JPEG compression and image size \cite{grommelt2024jpeg}.
In the realm of AI-generated music, we found that both the file format and padding of silence can impact how a detector classifies songs, but their causes are different. 
\looseness=-1

\section{Audit design}
\label{sec:design}

\begin{table}[t]
\centering
\footnotesize
\setlength{\tabcolsep}{2.5pt}
\begin{tabular*}{\columnwidth}{@{\extracolsep{\fill}}lll@{}}
\toprule
System (models) & Input seen by model & Training data \\
\midrule
LF-fakeprint \cite{dugelay2026robust} (6) & 30\,s, mean spectrum & FMA / Suno or Udio \\
Linear fp., same repo. (1) & 30\,s, mean spectrum & FMA / SONICS \\
Linear fp. \cite{afchar2025fourier} (2)$^\dagger$ & 180\,s, mean spectrum & FMA / Suno, SONICS \\
Spectrogr. CNN \cite{afchar2025challenges} (1) & eight 0.78\,s slices & FMA / autoenc. FMA \\
BAMM CNN \cite{lopezayala2026bamm} (2) & 5\,s windows, 8\,kHz & FMA / SONICS \\
SpecTTTra \cite{rahman2025sonics} (6) & 5 or 120\,s; \textbf{zeros at end} & SONICS \\
MusicDET \cite{han2026musicdet} (1)$^\dagger$ & centre 4\,s & FMA / none \\
SOFIA \cite{han2026sofia} (1) & 40\,s; \textbf{zeros both sides} & as released \\
CLAM \cite{batra2025clam} (1)$^\ddagger$ & 90\,s; \textbf{zeros at end} & as released \\
\bottomrule
\end{tabular*}
\caption{Audited systems with their number of trained models. Training data are given as human / generated. Bold marks systems that pad short inputs with zeros. $^\dagger$\,No trained model was released; we trained it from the published procedure on data outside the audit sample. $^\ddagger$\,Scored in fixed batches (see text).}
\label{tab:detectors}
\end{table}

This section describes the detectors, the data, and the paired tests with which we isolated each property; the supplementary material (Supp.) documents each in detail.

We audited eight published systems with public code (\cref{tab:detectors}), several of which release more than one trained model.
We trained three models ourselves (dagger; Supp.~A.2).
We prepared each track file as the released code does, and we used the official decision rule, a threshold of 0.5 on the output of the model.
Out of the twenty-one, sixteen models scored every track, and as the five models with long inputs are slow on a CPU, they scored parts of the sample: the 120\,s SpecTTTra models 2,603 tracks, SOFIA 1,548 and CLAM 788.
For SOFIA we audited the released model with one encoder (G1, MERT), as the full system was beyond our CPU budget.
For CLAM, its released code allows the recordings of a batch to influence one another \cite{oh2026artifactnet}, so a CLAM score is defined only together with a batch. We therefore scored every recording in batches of 16, the size in the released training scripts, together with 15 full-length human recordings, and we counted a recording as flagged when it was flagged in the majority of 21 such batches (Supp.~A.4).
\looseness=-1

With the released code, our detection rates on the SONICS test set were 92\%, 86\% and 80\% for the 120\,s models, against the published 96\%, 86\% and 79\%, and 61\% to 68\% for the 5\,s models, against 63\% to 71\% (\cref{tab:agg}). CLAM, with every recording scored alone, flagged 87.5\% of the full-length human tracks, against 86\% of real recordings in \cite{oh2026artifactnet}.
Our own implementation of the SpecTTTra preprocessing reproduced the released scores to six decimals (Supp.~A.3).
\looseness=-1

The human tracks that we rely on were released in 2021 or earlier: 3,964 FMA clips of 30\,s \cite{defferrard2017fma}, 3,784 full-length Jamendo tracks (3,434 instrumental tracks and 350 songs with vocals), 764 MagnaTagATune clips of 29\,s \cite{law2009mtat} and 112 ccMixter tracks.
We note that FMA is also the human music in the training data of five systems, so FMA rates may be overly optimistic.
The data also has 2,172 tracks that their uploaders label as human but that were uploaded after generators existed, and 3,932 AI-generated tracks.
Of the generated tracks we used here 1,250 clips of 30\,s cut from official SONICS songs and 1,200 Suno tracks that we generated.
\looseness=-1

A mere difference in false positives that a detector presents between two datasets does not identify the cause of such a difference due to many confounding elements, so we proceeded in four steps.
(i)~\emph{Observation}: we looked for gaps in the false-positive rate between sets of human music.
(ii)~\emph{Intervention}: we changed the suspected property of the same recordings, while having the music fixed.
(iii)~\emph{Mechanism}: to learn how the property causes a flag, we changed one factor of the detector's own processing at a time, and we checked whether its training data could have taught it this response.
(iv)~\emph{Consequence}: we scored the songs of a published benchmark twice, once as the released code does and once with the cause removed.
\looseness=-1

For the length property of a file, we built a \emph{padding set} of 100 full-length human tracks.
We cut excerpts of 20 to 110\,s from each track and scored every excerpt twice: once with the released code, which fills the rest of the input with zeros, and once with the excerpt repeated until the input was full.
Because the repeated excerpt holds the same music and no silence, it serves as the control.
We repeated this test on 100 human songs with vocals and on 100 Suno tracks. To measure the effect on a benchmark, we also scored songs of the official SONICS test set at their original length, with and without padding: 60 from each generator group, and a random sample of 600 generated songs.
For the format property of a file, we built a \emph{processing set} of 408 human tracks and scored each track with up to 14 changes of format (lossy encoding with three codecs, or resampling).
As the control, we applied up to nine kinds of processing that change the audio but not the format, such as limiting, equalisation and small changes of speed.
Of the 21 models, 17 scored this set: all 16 that scored the whole sample, and SOFIA G1. SOFIA G1 and the spectrogram CNN scored 100 of its tracks.
\looseness=-1

We report exact binomial intervals and exact McNemar tests for paired conditions.
The detection rate is the share of generated songs that a model flags (sensitivity in \cite{rahman2025sonics}).
To compare scores without a threshold we used the AUROC; a value below 0.5 means that human tracks tend to score higher than generated tracks.

\section{Results}
\label{sec:results}

\subsection{False-positive rates on human music}
\label{sec:base}

\begin{table}[h!]
\centering
\footnotesize
\setlength{\tabcolsep}{3.1pt}
\caption{Share of tracks flagged (\%) at the released threshold by the 16 models that scored the whole sample. Jam.: instrumental Jamendo tracks; Voc.: Jamendo songs with vocals; MTAT: MagnaTagATune; SON.: 750 generated Suno clips of SONICS. For the spectrogram CNN, FMA excludes the clips in its training data (3,033 remain). Format test: largest change (points) after a change of format of the same 408 human tracks (100 for the CNN); bold: above 10. $^\dagger$\,Trained by us.}
\label{tab:base}
\begin{tabular*}{\columnwidth}{@{\extracolsep{\fill}}lrrrrrr@{}}
\toprule
 & \multicolumn{4}{c}{Human flagged (\%)} & AI (\%) & Format \\
\cmidrule(lr){2-5}\cmidrule(lr){6-6}\cmidrule(l){7-7}
Model & FMA & Jam. & Voc. & MTAT & SON. & test \\
\midrule
LF-fp., Suno v5 & 1.9 & 1.4 & 0.3 & 99.9 & 100.0 & \textbf{$+$98.8} \\
LF-fp., Suno v5 (aug.) & 2.5 & 2.9 & 0.9 & 51.7 & 57.5 & \textbf{$+$83.1} \\
LF-fp., Suno v3.5 & 1.7 & 2.8 & 0.6 & 1.0 & 97.1 & $+$5.4 \\
LF-fp., Suno v3.5 (aug.) & 2.0 & 1.9 & 0.0 & 0.8 & 92.7 & $+$2.2 \\
LF-fp., Udio & 2.4 & 6.1 & 0.6 & 2.7 & 0.5 & $+$8.8 \\
LF-fp., Udio (aug.) & 7.0 & 14.7 & 10.9 & 9.4 & 0.4 & \textbf{$+$12.0} \\
Linear fp. 16\,kHz & 0.6 & 0.2 & 0.3 & 32.5 & 100.0 & \textbf{$+$64.0} \\
Linear fp. 44.1\,kHz$^\dagger$ & 0.1 & 0.1 & 0.0 & 0.0 & 0.0 & 0.0 \\
Linear fp. 16\,kHz$^\dagger$ & 1.7 & 0.5 & 0.0 & 62.4 & 100.0 & \textbf{$+$94.4} \\
\addlinespace[2pt]
Spectrogram CNN & 4.0 & 1.7 & 0.6 & 0.0 & 0.0 & \textbf{$+$14.0} \\
BAMM, clean & 0.1 & 0.1 & 0.6 & 0.0 & 99.9 & $+$0.5 \\
BAMM, broadcast & 0.5 & 0.4 & 1.4 & 0.0 & 99.9 & $-$0.2 \\
\addlinespace[2pt]
SpecTTTra-$\alpha$ 5\,s & 9.6 & 7.7 & 10.9 & 4.5 & 88.8 & $-$2.0 \\
SpecTTTra-$\beta$ 5\,s & 6.1 & 6.0 & 5.7 & 3.9 & 81.5 & \textbf{$+$14.7} \\
SpecTTTra-$\gamma$ 5\,s & 3.6 & 5.6 & 5.1 & 2.5 & 81.2 & $+$1.5 \\
\addlinespace[2pt]
MusicDET$^\dagger$ & 5.5 & 9.0 & 0.9 & 94.9 & 87.6 & \textbf{$+$91.4} \\
 
\bottomrule
\end{tabular*}
\end{table}

We begin with how often each model flags human music: \cref{tab:base} reports the false-positive rates of the 16 models that scored the whole sample.
On FMA and Jamendo, whose files are in common web formats, these models flagged between 0.1\% and 14.7\% of the human tracks.
Two patterns in the table are worth noting and do not come from the music itself.
First, five models flagged 32.5\% to 99.9\% of MagnaTagATune, whose clips are low-bitrate MP3 files. These models are the same five models that moved most in the paired format test (last column, \cref{sec:codec}).
Second, the models with long inputs flagged 1.6\% to 26.7\% of full-length human tracks but 54.5\% to 96.8\% of the 30\,s FMA clips (Supp.~B.2), even though these clips are human music released before 2018.
\looseness=-1

\subsection{The effect of padding}
\label{sec:padding}

\begin{figure*}[t]
\centering
\includegraphics[width=\textwidth]{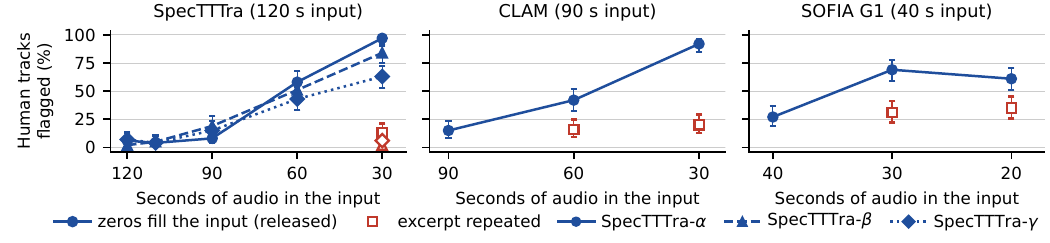}
\caption{Share of 100 human tracks flagged against the duration (seconds) of audio in the model input. Filled markers: released code, the rest of the input is padded with zeros. Open markers: the same excerpt repeated to fill the input, at every length at which we ran this control. Bars are exact 95\% intervals. \Cref{tab:padding} has the same test for 100 Suno tracks.}
\label{fig:padding}
\end{figure*}

\begin{table}[h!]
\centering
\footnotesize
\setlength{\tabcolsep}{3.4pt}
\begin{tabular*}{\columnwidth}{@{\extracolsep{\fill}}lrrrrrrr@{}}
\toprule
 & \multicolumn{4}{c}{100 human tracks} & \multicolumn{3}{c}{100 Suno tracks} \\
\cmidrule(lr){2-5}\cmidrule(l){6-8}
 & full & zeros & noise & rep. & full & zeros & rep. \\
\midrule
SpecTTTra-$\alpha$ & 6 & 97 & 97 & 13 & 7 & 99 & 13 \\
SpecTTTra-$\beta$ & 2 & 84 & 84 & 2 & 0 & 84 & 3 \\
SpecTTTra-$\gamma$ & 7 & 63 & 63 & 6 & 4 & 69 & 5 \\
CLAM & 15 & 92 & 36 & 20 & 36 & 98 & 25 \\
SOFIA G1 & 27 & 69 & 37 & 31 & 63 & 88 & 64 \\
 
\bottomrule
\end{tabular*}
\caption{Tracks flagged out of 100. ``Full'': audio fills the model input. Other columns: a 30\,s excerpt, with the rest of the input filled with zeros (released code), white noise at $-60$\,dB, or repetitions of the excerpt. Exact 95\% intervals are within $\pm$10.2 points.}
\label{tab:padding}
\end{table}

SpecTTTra, CLAM and SOFIA take inputs of 120, 90 and 40\,s, and their code fills a shorter song with zeros.
A 30\,s clip therefore reaches SpecTTTra as 30\,s of music followed by 90\,s of digital silence.
We tested whether the models respond to this silence rather than to the music.
\Cref{fig:padding} and \cref{tab:padding} show the test on the padding set.
\looseness=-1

For all three systems, the more zeros the input had, the more often the models flagged it.
For instance, SpecTTTra-$\alpha$ flagged 6 of the 100 whole human tracks, 58 of the 60\,s excerpts and 97 of the 30\,s excerpts, but only 13 when the 30\,s excerpt was repeated to fill the input.
This demonstrates that the model responded to the padding, not to the actual music. CLAM and SOFIA G1 showed a similar pattern (\cref{tab:padding}).
The difference between zeros and repetition was significant for every model (exact McNemar test, $p<10^{-11}$), and it held before any threshold is applied and, for CLAM, under four other ways of forming batches (Supp.~C.3, C.4).
Furthermore, this finding was not limited to these 100 tracks: pooled with the songs with vocals and with FMA clips, padding with zeros flagged 66\% to 97\% of 277 to 400 human excerpts of 30\,s per model, whereas repetition flagged 3\% to 22\% (Supp.~C.2).
By contrast, the 16 other models, which never pad a 30\,s file, did not flag the 30\,s FMA clips more often than the full-length Jamendo tracks by more than 3 points (\cref{tab:base}).
The effect thus follows from how a model fills its input, not from which model it is.
\looseness=-1

To test whether the models respond to silence in general or only to exact zeros, we replaced the zeros with white noise.
As a result, CLAM and SOFIA G1 responded mostly to exact zeros: with noise at $-60$\,dB their counts fell from 92 and 69 to 36 and 37.
For SpecTTTra, noise at $-60$\,dB lies below the floor of the preprocessing and changed nothing; with noise at $-20$\,dB, SpecTTTra-$\alpha$ still flagged all 100 excerpts, SpecTTTra-$\beta$ 49 and SpecTTTra-$\gamma$ only 3 (Supp.~C.5).
\looseness=-1

Padding raised the score of generated tracks as it did for human tracks (\cref{tab:padding}): it shifts any short file towards the verdict ``generated'', whatever its type.
The key question is whether a padded score still separates generated from human music, but these Suno tracks cannot answer it, as SpecTTTra missed them even at full length. \Cref{sec:sonics} answers it with benchmark songs, which SpecTTTra does detect.
\looseness=-1

\subsection{Mechanism: why padding raises the score}
\label{sec:mechanism}

\begin{table}[h!]
\centering
\footnotesize
\setlength{\tabcolsep}{4pt}
\begin{tabular*}{\columnwidth}{@{\extracolsep{\fill}}llrrr@{}}
\toprule
Zeros in the input & Mean and SD from & $\alpha$ & $\beta$ & $\gamma$ \\
\midrule
none (whole track) & the track & 6 & 2 & 7 \\
90\,s after the music & the whole input (released) & 97 & 84 & 63 \\
90\,s after the music & the music only & 15 & 3 & 13 \\
none (whole track) & a padded input & 81 & 70 & 10 \\
\bottomrule
\end{tabular*}
\caption{Which part of padding causes the flags: human tracks flagged by the three 120\,s SpecTTTra models, out of 100. Each row combines the presence of zeros with the mean and standard deviation (SD) used to standardise the spectrogram. Other placements of the zeros are in Supp.~C.6.}
\label{tab:mech}
\end{table}

We studied the mechanism in SpecTTTra, whose preprocessing is simple enough to change one step at a time.
SpecTTTra turns its input into a mel spectrogram.
Its preprocessing then standardizes this image: it subtracts the mean of all values and divides by their standard deviation, and both are computed over the whole input, including the padded part.
In an input with 30\,s of music, three quarters of the image is digital silence, and the silence pulls the mean down and makes the standard deviation larger, so the music reaches the network at a higher level and with less contrast than it has in a full input.
For example, if the music has a mean of $-30$\,dB and a standard deviation of 12\,dB and the silence sits at $-80$\,dB, the music has a mean of about $+1.7$ and a standard deviation of about 0.5 after standardization, in place of 0 and 1.
Padding thus changes two things at once: it adds silent frames, and it changes how the music itself is presented.
We designed three tests to separate the two (\cref{tab:mech}).
\looseness=-1

We first kept the zeros but computed the mean and the standard deviation from the music alone.
The counts then returned to the level of whole tracks, wherever the zeros were placed (6 to 15, 0 to 3 and 12 to 13 for the three models).
In other words, without the change in standardization, the zeros did not raise the score.

We then took a whole track, with no silence, and standardized it as if it filled a quarter of the input.
SpecTTTra-$\alpha$ flagged 81 tracks (97 with padding) and SpecTTTra-$\beta$ 70 (84), but SpecTTTra-$\gamma$ only 10 (63); this model needs the zeros and the changed standardization together.

With the standardization released by the authors of SpecTTTra, the result unexpectedly also depended on where the zeros were placed, although the mean and standard deviation do not: SpecTTTra-$\beta$ flagged 84 excerpts with the zeros after the music, 16 with the zeros before, and 2 with zeros on both sides.

Finally, we asked whether the models learned this response from their training data.
If most padded training songs were generated, a model would learn that padding means generated music.
In the SONICS training set, however, the opposite holds: 0.8\% of the generated and 2.5\% of the human songs are short enough to be padded, and none of 400 generated training songs that we sampled ends with 1\,s of silence (Supp.~C.6).
If models did learn from these data, then a padded song should be more likely to be classified as human music. 
Padding therefore does not trigger a learned rule. It gives the models an input unlike any in their training data (a covariate shift), and on this unfamiliar input they answer ``generated'', even when the input is pure silence (Supp.~C.5).
\looseness=-1

\subsection{Consequence: a benchmark counts padding as detection}
\label{sec:sonics}

\begin{table}[t]
\centering
\footnotesize
\setlength{\tabcolsep}{2.2pt}
\begin{tabular*}{\columnwidth}{@{\extracolsep{\fill}}l@{\hspace{3pt}}rrr@{\hspace{5pt}}rrr@{\hspace{5pt}}rrr@{\hspace{5pt}}rrr@{}}
\toprule
 & \multicolumn{3}{c}{Human (\%)} & \multicolumn{3}{c}{Udio 32} & \multicolumn{3}{c}{Suno v2} & \multicolumn{3}{c}{Long} \\
\cmidrule(lr){2-4}\cmidrule(lr){5-7}\cmidrule(lr){8-10}\cmidrule(l){11-13}
Scoring & $\alpha$ & $\beta$ & $\gamma$ & $\alpha$ & $\beta$ & $\gamma$ & $\alpha$ & $\beta$ & $\gamma$ & $\alpha$ & $\beta$ & $\gamma$ \\
\midrule
\multicolumn{13}{@{}l}{\emph{120\,s models}} \\
\quad zeros (released) & 97 & 84 & 70 & 60 & 43 & 23 & 32 & 49 & 58 & 235 & 238 & 240 \\
\quad audio repeated & 11 & 3 & 4 & 1 & 2 & 5 & 9 & 4 & 41 & 234 & 237 & 240 \\
\quad masked normalisation & 12 & 2 & 12 & 1 & 0 & 10 & 9 & 6 & 51 & 235 & 238 & 240 \\
\multicolumn{13}{@{}l}{\emph{5\,s models}} \\
\quad one crop & -- & -- & -- & 14 & 11 & 4 & 45 & 24 & 25 & 238 & 237 & 239 \\
\quad mean over windows & 6 & 2 & 3 & 13 & 9 & 5 & 37 & 16 & 17 & 240 & 239 & 240 \\
\bottomrule
\end{tabular*}
\caption{Scoring short files without padding: SpecTTTra with padding (first row) and other ways of scoring. Human: 30\,s human excerpts flagged (\%, of 400, lower is better). Udio~32 (33\,s songs), Suno~v2 (80\,s songs) and Long (105\,s or more): SONICS test songs detected (count, of 60, 60 and 240; higher is better). Masked normalisation pads with zeros but standardises with the music only. --: not tested.}
\label{tab:sonics}
\end{table}

Because padding shifts any short file towards ``generated'', a benchmark with most of its short songs being generated may count this shift as detection. This means that the benchmark may be inflated.
This is the case in SONICS: in its test set, \n{6,762}{12,778} generated songs (52.9\%) but only \n{355}{13,237} human songs (2.7\%) are shorter than the 120\,s input.
A rule that flags every song shorter than 120\,s would thus detect 52.9\% of the generated songs at a false-positive rate of 2.7\%.
Moreover, 6,733 of the short songs come from Udio~32, Suno~v2 and Suno~v3, none of which is in the training set, so the benchmark credits a model with detecting unseen generators whether or not it actually recognizes them or just simply recognizes the padding.
\looseness=-1

\begin{table}[h!]
\centering
\footnotesize
\setlength{\tabcolsep}{4pt}
\begin{tabular*}{\columnwidth}{@{\extracolsep{\fill}}lrrrrrr@{}}
\toprule
 & \multicolumn{3}{c}{All songs} & \multicolumn{3}{c}{Under 120\,s} \\
\cmidrule(lr){2-4}\cmidrule(l){5-7}
Scoring & $\alpha$ & $\beta$ & $\gamma$ & $\alpha$ & $\beta$ & $\gamma$ \\
\midrule
\multicolumn{7}{@{}l}{\emph{120\,s models}} \\
\quad published \cite{rahman2025sonics} & 96 & 86 & 79 & -- & -- & -- \\
\quad zeros (released) & 92 & 86 & 80 & 86 & 74 & 62 \\
\quad audio repeated & 56 & 56 & 67 & 18 & 17 & 38 \\
\quad masked normalisation & 55 & 56 & 71 & 18 & 17 & 46 \\
\addlinespace[2pt]
\multicolumn{7}{@{}l}{\emph{5\,s models}} \\
\quad published \cite{rahman2025sonics} & 71 & 69 & 63 & -- & -- & -- \\
\quad one crop (released) & 68 & 61 & 61 & 40 & 27 & 27 \\
\quad windows averaged & 69 & 61 & 60 & 41 & 27 & 24 \\
 
\bottomrule
\end{tabular*}
\caption{Detection rate (\%) of SpecTTTra on the generated songs of the SONICS test set: published values and our estimates from a random sample of 600 songs, weighted by generator and length. The 95\% intervals are within $\pm$2.4 points for all songs and $\pm$4.4 for short songs.}
\label{tab:agg}
\end{table}

We drew a random sample of 600 generated songs from the test set with a fixed seed and scored it in five ways (\cref{tab:agg}).
We weighted each group of songs, by generator and length, with its share of the test set (raw counts in Supp.~D.2).
With the released code, the 120\,s models detected 92\%, 86\% and 80\%, against the published 96\%, 86\% and 79\%.
Without padding they detected only 55\% to 71\%.
The whole loss fell on the short songs, of which they detected 17\% to 46\% in place of 62\% to 86\%.
For the 255 songs that fill the input, padding plays no role, and the models detected 249, 253 and 255.
\looseness=-1

The SONICS paper reports that the 120\,s models detect 16 to 25 points more generated songs than the 5\,s models, and with the released code we found 19 to 25 points.
Without padding, SpecTTTra-$\alpha$ was 12 to 13 points below its 5\,s version, SpecTTTra-$\beta$ 5 points below, and SpecTTTra-$\gamma$ 6 to 11 points above.
The published gain in detection rate therefore comes mostly from padded short songs.
That said, our tests do not affect the higher specificity that the paper reports for the 120\,s models, because only 2.7\% of the human test songs are short.
\looseness=-1

\begin{table}[h!]
\centering
\footnotesize
\setlength{\tabcolsep}{2.6pt}
\begin{tabular*}{\columnwidth}{@{\extracolsep{\fill}}l@{\hspace{4pt}}rrr@{\hspace{7pt}}rrr@{\hspace{7pt}}rrr@{}}
\toprule
 & \multicolumn{3}{c}{Human (\%)} & \multicolumn{3}{c}{Generated (\%)} & \multicolumn{3}{c}{AUROC} \\
\cmidrule(lr){2-4}\cmidrule(lr){5-7}\cmidrule(l){8-10}
 & $\alpha$ & $\beta$ & $\gamma$ & $\alpha$ & $\beta$ & $\gamma$ & $\alpha$ & $\beta$ & $\gamma$ \\
\midrule
\multicolumn{10}{@{}l}{\emph{Udio 32, 33\,s, 223 songs}} \\
\quad zeros (released) & 99 & 90 & 83 & 96 & 65 & 41 & .27 & .43 & .27 \\
\quad audio repeated & 0 & 0 & 1 & 2 & 5 & 14 & .87 & .80 & .81 \\
\quad 5\,s windows & 1 & 1 & 0 & 18 & 12 & 3 & .90 & .85 & .92 \\
\addlinespace[2pt]
\multicolumn{10}{@{}l}{\emph{Suno v2, 80\,s, 82 songs}} \\
\quad zeros (released) & 3 & 19 & 41 & 55 & 83 & 95 & .92 & .92 & .92 \\
\quad audio repeated & 0 & 0 & 1 & 21 & 7 & 66 & .94 & .76 & .93 \\
\quad 5\,s windows & 0 & 1 & 0 & 67 & 27 & 39 & .97 & .91 & .97 \\
 
\bottomrule
\end{tabular*}
\caption{Short generated songs of two generators that are absent from the training data (random sample of the test set) against 350 human songs with vocals, cut to the same length, stored in the file format of the SONICS songs and scored in the same way: share flagged, and AUROC of generated against human.}
\label{tab:lm}
\end{table}

A padded human file is flagged as well, so a high detection rate on padded songs need not reflect the songs.
To test this directly, we compared short generated songs with human songs of the same length, scored in the same way (\cref{tab:lm}).
The human songs were our 350 songs with vocals, cut to 33\,s and to 80\,s and stored in the file format of the SONICS songs.
For Udio~32, whose songs are 33\,s long, the 120\,s models flagged 96\%, 65\% and 41\% of the generated songs and 99\%, 90\% and 83\% of the human songs.
The AUROC was 0.27 to 0.43: among padded inputs, human songs tended to score higher than generated songs.
In other words, the detection rate that the benchmark reports for this generator is not complete evidence of detection; it is the rate at which the models flag any padded input of this length.
Without padding, the scores did separate the two groups (AUROC 0.80 to 0.87 with repetition and 0.85 to 0.92 with 5\,s windows), although few generated songs crossed the threshold.
For Suno~v2, whose songs are 80\,s long, the models flagged 3\% to 41\% of the human songs and the AUROC was 0.92 with padding, so part of the detection of this generator is real.
\looseness=-1

\subsection{Scoring without padding}
\label{sec:fixes}

If padding causes the false positives, scoring without padding should remove them.
We compared three ways of doing this, none of which needs retraining (\cref{tab:sonics}).
Repetition flagged 3\% to 11\% of the 30\,s human excerpts in place of 70\% to 97\%.
Masked normalisation, which pads with zeros but standardises with the music alone, flagged 2\% to 12\%.
Averaging the scores of the six 5\,s windows of an excerpt, with the 5\,s model, flagged 2\% to 6\%.
Repetition and masked normalisation still give the 120\,s models an input that they never saw in training, and this can fail: with masked normalisation, they detected only 0, 14 and 22 of 60 Udio~130 songs cut to 30\,s, although they detect these songs at full length. Averaged windows avoid this, because the 5\,s model sees only inputs of the length it was trained on. They also detected all 255 long songs of the random sample, and flagged 4, 4 and 3 of the 100 whole human tracks, against 12, 3 and 8 for a single 5\,s crop.
\looseness=-1

Scoring without padding lowered the detection rate of short generated songs: the windowed 5\,s models detected 24\% to 41\% of the short test songs.
This loss does not mean that padding helped detection.
Against human songs of the same length and format, the padded scores ranked the generated Udio~32 songs below the human songs (AUROC 0.27 to 0.43), whereas repetition and averaged windows ranked them above (0.80 to 0.92; \cref{tab:lm}).
\looseness=-1

\subsection{Format: the second property}
\label{sec:codec}

Length is not the only property of a music file that a detector can mistake for evidence.
In \cref{tab:base}, five models flagged 32.5\% or more of MagnaTagATune, whose clips are low-bitrate MP3 files.
We therefore applied the same steps to the format of a file.

On the processing set, a change of format moved the flag rate of 9 of the 17 models by more than 10 points (by 12 to 99 points, each $p<0.001$ after Bonferroni correction), in six of the seven systems that scored this set (Supp.~E.1 lists every model).
The effect was not limited to one kind of model: a CNN on spectrogram slices rose from 3 to 17 of 100 tracks after resampling to 16\,kHz, and MusicDET, a likelihood model that we trained ourselves, from 8.6\% to all 408 tracks after MP3 encoding at 32\,kbps.
By contrast, processing that changes the audio but not the file format, including a treble cut of 12\,dB, moved none of the 15 models by more than 5 points.
The one system that did not move, BAMM, converts every input to one format before scoring it.
\looseness=-1

To see how such a response arises, we examined the fakeprint models.
They classify the average spectrum of a track \cite{afchar2025fourier,dugelay2026robust}, and the generated songs that they are trained on are often stored at low bitrates, at which the encoder removes the high frequencies.
To test whether such a model responds to the missing band itself, we applied a steep low-pass filter to the decoded audio of the 408 tracks, without any lossy encoding, and scored the result at five cutoff frequencies (Supp.~E.3). Unlike the treble cut of the control, which only turns the high frequencies down, this filter removes them completely, as a low-bitrate encoder does.
The released LF-fakeprint model for Suno~v5 \cite{dugelay2026robust} flagged 1.2\% of the tracks in their original files and every track at every cutoff from 5.5 to 7.6\,kHz, so it responds to an empty band wherever the band begins.
The two linear models instead followed one specific boundary.
They flagged at most 0.5\% of the tracks whose spectrum ended at 7.6\,kHz, but 75.2\% and 50.5\% at 7.3\,kHz, which is where the spectrum of the SONICS songs ends, and at most 1.5\% at 5.5\,kHz.
These models therefore appear to have learned where the spectrum of their generated training files ends, a property that separated the types of their training data, and they flag human music whose spectrum ends at the same boundary.
\looseness=-1

Converting every training file and every scored file to one common format removes this cue: on the same human tracks stored as mono MP3 at 32\,kbps, a linear model trained in this way flagged 3.7\% instead of 77.5\%, and at most 5.1\% under seven encodings.
Format matching, however, has one cost: when all files are already of high quality, it detects less AI-generated music at the same false-positive rate (Supp.~E.4).
\looseness=-1

\section{Discussion}
\label{sec:discussion}

Our findings show that detectors respond to a set of basic properties of a music file, not only to the music in it.
The padding effect and the format effect have different origins.
Padding creates inputs that the training data did not contain, so any model with a fixed input longer than the song it scores can demonstrate the effect.
Format separates the labels wherever generated and human training files are stored differently, so any model trained on such data can learn it, and any benchmark built from such data rewards it.
Short files are common in research data: FMA and MagnaTagATune distribute clips of about 30\,s, and a recent benchmark uses such FMA clips as human music \cite{oh2026artifactbench}.
Our findings motivate three recommendations.
(1)~\emph{Do not fill short inputs with zeros}: average the scores of windows of the trained input length, and compute the mean and standard deviation for standardization from the audio only.
(2)~\emph{Give the AI-generated and the human-made songs of a benchmark the same lengths and file format}, in training and in testing, or report results separately by length and format.
(3)~\emph{Report false positives on independent human music} that was released before generators existed, separately for short files.
For users of the detectors audited here, a flag triggered by a short music file is not full evidence of generation.
\ifarxiv The scores and the code (Supp.~F) will be public with the paper.\else The scores and the code are in the supplementary archive (Supp.~F) and will be public with the paper.\fi
\looseness=-1

\section{Limitations}
\label{sec:limits}

An audit of this kind can show that a verdict is unreliable, but not what a fair verdict would look like.
We treated a track as human-made when it was released before text-to-song services existed, which avoids false labels but excludes music produced in recent times and music made by people with the help of AI tools, for which a binary verdict may not be meaningful at all.
We measured how often detectors flag human music, not what follows from a flag: the harm to a musician depends on whether a platform labels, demonetizes or removes the track, and on whether the musician can appeal.
Finally, removing padding and matching formats lowers false positives, but no method makes a probabilistic accusation certain, so the question of who bears the cost of an error remains.
\looseness=-1

\section*{Acknowledgments}
Disclosure of AI-generated content: Claude (Anthropic) was used in editing parts of the paper in grammar. It also ran some experiments under the direction of the authors, who are responsible for the content.

\bibliographystyle{IEEEtran}
\bibliography{refs_icme}

\begin{thebibliography}{10}
\providecommand{\url}[1]{#1}
\csname url@samestyle\endcsname
\providecommand{\newblock}{\relax}
\providecommand{\bibinfo}[2]{#2}
\providecommand{\BIBentrySTDinterwordspacing}{\spaceskip=0pt\relax}
\providecommand{\BIBentryALTinterwordstretchfactor}{4}
\providecommand{\BIBentryALTinterwordspacing}{\spaceskip=\fontdimen2\font plus
\BIBentryALTinterwordstretchfactor\fontdimen3\font minus
  \fontdimen4\font\relax}
\providecommand{\BIBforeignlanguage}[2]{{%
\expandafter\ifx\csname l@#1\endcsname\relax
\typeout{** WARNING: IEEEtran.bst: No hyphenation pattern has been}%
\typeout{** loaded for the language `#1'. Using the pattern for}%
\typeout{** the default language instead.}%
\else
\language=\csname l@#1\endcsname
\fi
#2}}
\providecommand{\BIBdecl}{\relax}
\BIBdecl

\bibitem{rahman2025sonics}
M.~A. Rahman, Z.~I.~A. Hakim, N.~H. Sarker, B.~Paul, and S.~A. Fattah,
  ``{SONICS}: Synthetic or not - identifying counterfeit songs,'' in
  \emph{Proc. Int. Conf. Learning Representations (ICLR)}, 2025.

\bibitem{afchar2025fourier}
D.~Afchar, G.~Meseguer-Brocal, K.~Akesbi, and R.~Hennequin, ``A {F}ourier
  explanation of {AI}-music artifacts,'' in \emph{Proc. Int. Soc. Music
  Information Retrieval Conf. (ISMIR)}, 2025.

\bibitem{batra2025clam}
A.~Batra, D.~Sharma, K.~Thukral, R.~Bhatia, N.~Batra, and A.~Gautam, ``Melody
  or machine: Detecting synthetic music with dual-stream contrastive
  learning,'' \emph{Trans. Machine Learning Research}, 2025.

\bibitem{han2026sofia}
Y.~Han \emph{et~al.}, ``Beyond artifacts: Towards generalizable synthetic song
  detection via music-intrinsic features,'' \emph{arXiv:2606.16612}, 2026.

\bibitem{deezer2026ai}
{Deezer}, ``{AI}-generated tracks now represent 44\% of all new uploaded
  music,'' Press release,
  \url{https://newsroom-deezer.com/2026/04/ai-generated-tracks-represent-44-of-new-uploaded-music/},
  Apr. 2026.

\bibitem{dugelay2026robust}
E.~Dugelay, T.~Barand, A.~Laouar, B.~Campeas, D.~Afchar, and R.~Hennequin,
  ``Improved robustness in {AI}-generated music detection,''
  \emph{arXiv:2607.27454}, 2026.

\bibitem{lopezayala2026bamm}
D.~L{\'o}pez-Ayala, F.~Garc{\'i}a de~la Cruz, P.~Zinemanas, E.~Molina, and
  M.~Rocamora, ``Assessing {AI}-generated music detection in real-world
  broadcast monitoring,'' \emph{arXiv:2608.07359}, 2026.

\bibitem{han2026musicdet}
C.~Han, H.~Wang, and J.~Gui, ``{MusicDET}: Zero-shot {AI}-generated music
  detection,'' in \emph{Proc. Int. Conf. Machine Learning (ICML)}, 2026.

\bibitem{crosvila2025arms}
L.~Cros~Vila, B.~L.~T. Sturm, L.~Casini, and D.~Dalmazzo, ``The {AI} music arms
  race: On the detection of {AI}-generated music,'' \emph{Trans. Int. Soc.
  Music Information Retrieval}, vol.~8, no.~1, pp. 179--194, 2025.

\bibitem{oh2026artifactnet}
H.~Oh, ``{ArtifactNet}: Detecting {AI}-generated music via forensic residual
  physics,'' \emph{arXiv:2604.16254}, 2026.

\bibitem{sroka2025augmentations}
T.~Sroka, T.~W{\k{e}}{\.z}owicz, D.~Sidorczuk, and M.~Modrzejewski,
  ``Evaluating fake music detection performance under audio augmentations,''
  \emph{arXiv:2507.10447}, 2025.

\bibitem{du2026incrementdet}
R.~Du, W.~Li, and Q.~He, ``{IncrementDET}: Continual {AI}-generated music
  detection via enrollment,'' \emph{arXiv:2611.32023}, 2026.

\bibitem{geirhos2020shortcut}
R.~Geirhos \emph{et~al.}, ``Shortcut learning in deep neural networks,''
  \emph{Nature Machine Intelligence}, vol.~2, no.~11, pp. 665--673, 2020.

\bibitem{sturm2014horse}
B.~L. Sturm, ``A simple method to determine if a music information retrieval
  system is a ``horse'','' \emph{IEEE Trans. Multimedia}, vol.~16, no.~6, pp.
  1636--1644, 2014.

\bibitem{muller2021silence}
N.~M. M{\"u}ller, F.~Dieckmann, P.~Czempin, R.~Canals, K.~B{\"o}ttinger, and
  J.~Williams, ``Speech is silver, silence is golden: What do
  {ASVspoof}-trained models really learn?'' \emph{arXiv:2106.12914}, 2021.

\bibitem{grommelt2024jpeg}
P.~Grommelt, L.~Weiss, F.-J. Pfreundt, and J.~Keuper, ``Fake or {JPEG}?
  revealing common biases in generated image detection datasets,''
  \emph{arXiv:2403.17608}, 2024.

\bibitem{afchar2025challenges}
D.~Afchar, G.~Meseguer-Brocal, and R.~Hennequin, ``{AI}-generated music
  detection and its challenges,'' in \emph{Proc. IEEE Int. Conf. Acoustics,
  Speech and Signal Processing (ICASSP)}, 2025.

\bibitem{defferrard2017fma}
M.~Defferrard, K.~Benzi, P.~Vandergheynst, and X.~Bresson, ``{FMA}: A dataset
  for music analysis,'' in \emph{Proc. Int. Soc. Music Information Retrieval
  Conf. (ISMIR)}, 2017.

\bibitem{law2009mtat}
E.~Law, K.~West, M.~I. Mandel, M.~Bay, and J.~S. Downie, ``Evaluation of
  algorithms using games: The case of music tagging,'' in \emph{Proc. Int. Soc.
  Music Information Retrieval Conf. (ISMIR)}, 2009.

\bibitem{oh2026artifactbench}
H.~Oh, ``{ArtifactBench}: Lineage-aware evaluation of {AI}-generated music
  detectors under distribution shift,'' \emph{arXiv:2609.23550}, 2026.

\end{thebibliography}

\clearpage
\newgeometry{left=0.85in,right=0.85in,top=0.75in,bottom=0.8in}
\onecolumn
\columnwidth=\textwidth \hsize=\textwidth \linewidth=\textwidth
\raggedbottom
\setlength{\parindent}{0pt}
\setcounter{section}{0}\setcounter{table}{0}\setcounter{figure}{0}
\makeatletter\renewcommand{\thesection}{\Alph{section}}\renewcommand{\thesectiondis}{\Alph{section}.}\makeatother
\renewcommand{\thetable}{S\arabic{table}}\renewcommand{\thefigure}{S\arabic{figure}}
\renewcommand{\theHsection}{supp.\Alph{section}}\renewcommand{\theHtable}{S\arabic{table}}\renewcommand{\theHfigure}{S\arabic{figure}}
\begin{center}{\LARGE Supplementary Material}\end{center}
\vspace{6pt}
\noindent \ifarxiv This supplementary material supports the paper with further tables and figures.\else This document supports the main paper with further tables and figures.\fi{} Its sections follow the paper: data and detectors (\cref{supp:data}), false-positive rates (\cref{supp:base}), padding (\cref{supp:padding}), the benchmark (\cref{supp:benchmark}), \ifarxiv file format (\cref{supp:format}) and the release of data and code (\cref{supp:archive}).\else file format (\cref{supp:format}) and the archive (\cref{supp:archive}).\fi{}

\section{Data and detectors}
\label{supp:data}

\subsection{Audit sample}
\label{supp:sample}

\keepnext
\noindent\begin{minipage}{\textwidth}
\begin{minipage}[t]{491.4pt}\tcap{stab:datasets}{Audit sample: 14,728 scored tracks. Lengths and formats are those of the files as distributed.}\centering\footnotesize\setlength{\tabcolsep}{5pt}
\begin{tabular*}{\linewidth}{@{\extracolsep{\fill}}lrrll@{}}
\toprule
Dataset & Tracks & Median length (s) & Median format & Release years \\
\midrule
\multicolumn{5}{@{}l}{\textit{Human, released 2021 or earlier}} \\
\quad FMA & 3,964 & 30 & MP3, 44.1 kHz, 256 kbps & 1896 to 2017 \\
\quad Jamendo, instrumental & 3,434 & 206 & MP3, 44.1 kHz, 190 kbps & 2005 to 2021 \\
\quad Jamendo, songs with vocals & 350 & 227 & MP3, 44.1 kHz, 193 kbps & 2008 to 2021 \\
\quad MagnaTagATune & 764 & 29 & MP3, 16 kHz, 32 kbps & 2009 \\
\quad ccMixter & 112 & 215 & MP3, 44.1 kHz, 256 kbps & 2020 to 2021 \\
\addlinespace
\multicolumn{5}{@{}l}{\textit{Human-labelled, 2022 or later or undated}} \\
\quad Jamendo & 720 & 189 & MP3, 44.1 kHz, 192 kbps & 2023 to 2026 \\
\quad Pixabay & 500 & 117 & MP3, 44.1 kHz, 256 kbps &  \\
\quad Internet Archive netlabels & 449 & 302 & MP3, 44.1 kHz, 320 kbps & 2024 to 2026 \\
\quad ccMixter & 253 & 200 & MP3, 44.1 kHz, 256 kbps & 2022 to 2026 \\
\addlinespace
\multicolumn{5}{@{}l}{\textit{Human-labelled, quarantined}} \\
\quad Pixabay & 250 & 138 & MP3, 44.1 kHz, 256 kbps &  \\
\addlinespace
\multicolumn{5}{@{}l}{\textit{AI-generated}} \\
\quad SONICS clips and references & 1,350 & 30 & MP3, 16 kHz, 37 kbps &  \\
\quad Suno, own collection & 1,200 & 170 & MP3, 48 kHz, 188 kbps &  \\
\quad Six open or commercial generators & 900 & 40 & FLAC, 48 kHz &  \\
\quad FakeMusicCaps & 482 & 10 & WAV, 16 kHz &  \\
 
\bottomrule
\end{tabular*}
\end{minipage}
\end{minipage}\par\blocksep

\subsection{Detectors and the models that we trained}
\label{supp:models}

\keepnext
\noindent\begin{minipage}{\textwidth}Three models had no released weights. We trained them from the published procedure on data that are disjoint from the audit sample; they are not the authors' models.\par\vspace{7pt}
\begin{minipage}[t]{491.4pt}\tcap{stab:detectors}{Audited systems. ``Input seen by the model'' follows the released inference code. Bold text marks the three systems that fill short inputs with zeros. $^\dagger$\,No trained model was released; we trained the model from the published training procedure on data that are disjoint from the audit sample (\cref{supp:models}). $^\ddagger$\,The score depends on the other recordings of the batch; we score with a controlled batch protocol (see the text and \cref{supp:clam}).}\centering\footnotesize\setlength{\tabcolsep}{5pt}
\begin{tabularx}{\linewidth}{@{}>{\raggedright\arraybackslash}p{2.9cm} >{\raggedright\arraybackslash}p{3.6cm} >{\raggedright\arraybackslash}p{3.6cm} >{\raggedright\arraybackslash}X >{\raggedright\arraybackslash}p{1.75cm}@{}}
\toprule
System & Models & Input seen by the model & Training data (human / generated) & Trained model \\
\midrule
LF-fakeprint \cite{dugelay2026robust} & 6: Suno v5, Suno v3.5 and Udio, each with and without augmentation & first 30\,s, average spectrum & FMA / Suno or Udio & released \\
Linear fakeprint, 16\,kHz (same repository) & 1 & first 30\,s, average spectrum & FMA / SONICS (undocumented) & released \\
Linear fakeprint \cite{afchar2025fourier} & 2: 44.1\,kHz and 16\,kHz & first 180\,s, average spectrum & FMA-medium / own Suno (44.1\,kHz) or SONICS (16\,kHz) & trained by us$^\dagger$ \\
Spectrogram CNN \cite{afchar2025challenges} & 1 & eight 0.78\,s slices, mean & FMA / autoencoder reconstructions & released \\
BAMM CNN \cite{lopezayala2026bamm} & 2: clean and broadcast & all 5\,s windows after transcoding to 8\,kHz, mean & FMA-medium / SONICS Suno v3.5 & released \\
SpecTTTra \cite{rahman2025sonics} & 6: $\alpha$, $\beta$, $\gamma$ at 5\,s and 120\,s & one crop of 5\,s or 120\,s; \textbf{zeros appended} & SONICS: human songs / Suno v3.5 and Udio~130 & released \\
MusicDET \cite{han2026musicdet} & 1 & centre 4\,s at 16\,kHz & FMA-medium / none & trained by us$^\dagger$ \\
SOFIA \cite{han2026sofia} & 1: G1 (MERT) & centre 40\,s; \textbf{zeros on both sides} & as released (includes SONICS) & released \\
CLAM \cite{batra2025clam} & 1$^\ddagger$ & first 90\,s; \textbf{zeros appended} & as released (Melody or Machine) & released \\
\bottomrule
\end{tabularx}
\end{minipage}
\end{minipage}\par\blocksep

\subsection{Checks of the scoring pipelines}
\label{supp:checks}

\keepnext
\noindent\begin{minipage}{\textwidth}\Cref{stab:repro} in \cref{supp:random} compares our detection rates with the published ones.\par\vspace{7pt}
\begin{minipage}[t]{491.4pt}\tcap{stab:validation}{Checks that compare our scoring pipelines with the released code or with published results.}\centering\footnotesize\setlength{\tabcolsep}{5pt}
\begin{tabularx}{\linewidth}{@{}>{\raggedright\arraybackslash}p{3.2cm} >{\raggedright\arraybackslash}X@{}}
\toprule
System & Check and result \\
\midrule
LF-fakeprint & Our preprocessing against the released preprocessing: scores agree to four decimals. The released models reach AUROC 0.979 to 0.9995 on the test features shipped with the repository. \\
SpecTTTra & On 60 official SONICS test songs from Udio~32, the $\alpha$, $\beta$ and $\gamma$ models detect 60, 43 and 23 at 120\,s and 14, 11 and 4 at 5\,s, that is 1.00, 0.72 and 0.38, and 0.23, 0.18 and 0.07. The SONICS paper reports detection rates of 0.96, 0.62 and 0.37, and 0.26, 0.18 and 0.10 (its Table~4). Our implementation of the released standardisation, which \cref{stab:mechanism} uses, reproduces the released scores to six decimals. \\
SOFIA & The repository's loader, encoders and head on three original tracks and two models against our excerpt-based pipeline: probabilities agree to five decimals. \\
CLAM & The released feature extractor on three tracks and two encoders against our embeddings: agreement to about $10^{-5}$. \\
BAMM CNN & The released inference functions are imported unmodified. Two software environments on 36 tracks: the largest score difference is $1.6\times10^{-4}$, and all decisions agree. \\
Spectrogram CNN & Released preprocessing and weights. The released evaluation draws random slices; we take eight evenly spaced slices so that scores are reproducible. \\
\bottomrule
\end{tabularx}
\end{minipage}
\end{minipage}\par\blocksep

\subsection{CLAM and the composition of the batch}
\label{supp:clam}

\keepnext
\noindent\begin{minipage}{\textwidth}A CLAM score depends on the other recordings in its batch. In the main paper, each recording is scored in batches of 16 with 15 human context recordings, and it counts as flagged when the majority of 21 such batches flags it.\par\vspace{7pt}
\begin{minipage}[t]{491.4pt}\tcap{stab:clam_batch_base}{CLAM false-positive rates on human tracks under three batch protocols. The second and third protocols are means over 21 batch draws.}\centering\footnotesize\setlength{\tabcolsep}{5pt}
\begin{tabular*}{\linewidth}{@{\extracolsep{\fill}}lrrrr@{}}
\toprule
 & & \multicolumn{3}{c}{Flagged (\%)} \\
\cmidrule(l){3-5}
Human tracks of the CLAM sample & Tracks & alone & 15 human context tracks & 16 of the same kind \\
\midrule
Full-length human tracks & 336 & 87.5 & 17.1 & 16.8 \\
Human clips under 90\,s (zero-padded) & 108 & 100.0 & 83.2 & 100.0 \\
 
\bottomrule
\end{tabular*}
\end{minipage}
\end{minipage}\par\blocksep

\subsection{Use of data}
\label{supp:use}

All human audio comes from the public sources in \cref{stab:datasets}. \ifarxiv The release contains scores, tables and code, and no audio.\else The archive contains scores, tables and code, and no audio.\fi{} No human participants took part in this study.

\section{False-positive rates}
\label{supp:base}

\subsection{All sets of the sample}
\label{supp:allsets}

\keepnext
\noindent\begin{minipage}{\textwidth}
\begin{minipage}[t]{491.4pt}\tcap{stab:base_a}{The 16 whole-sample models: share of tracks flagged at the released threshold. The last header row gives the number of tracks. All human tracks in the table were released in 2021 or earlier. ``Jamendo, instr.''\ and ``Jamendo, vocal'' are the instrumental tracks and the songs with vocals of the Jamendo set. MTAT is MagnaTagATune. The spectrogram CNN is evaluated on the 3,033 FMA tracks outside its training set. The SONICS columns are 30\,s clips in the format distributed by SONICS. ``Other generators'' pools 150 tracks each from six further generators (\cref{stab:othergen}). $^\dagger$\,Trained by us.}\centering\footnotesize\setlength{\tabcolsep}{5pt}
\begin{tabular*}{\linewidth}{@{\extracolsep{\fill}}lrrrrrrrr@{}}
\toprule
 & \multicolumn{4}{c}{Human tracks flagged (\%)} & \multicolumn{4}{c}{AI tracks flagged (\%)} \\
\cmidrule(lr){2-5}\cmidrule(l){6-9}
 & & Jamendo, & Jamendo, & & Own & SONICS & SONICS & Other \\
Detector model & FMA & instr. & vocal & MTAT & Suno & Suno & Udio & generators \\
 & 3,964 & 3,434 & 350 & 764 & 1,200 & 750 & 500 & 900 \\
\midrule
LF-fakeprint, Suno v5 & 1.9 & 1.4 & 0.3 & 99.9 & 95.8 & 100.0 & 100.0 & 2.6 \\
LF-fakeprint, Suno v5 (aug.) & 2.5 & 2.9 & 0.9 & 51.7 & 95.1 & 57.5 & 56.2 & 11.4 \\
LF-fakeprint, Suno v3.5 & 1.7 & 2.8 & 0.6 & 1.0 & 33.7 & 97.1 & 0.8 & 22.6 \\
LF-fakeprint, Suno v3.5 (aug.) & 2.0 & 1.9 & 0.0 & 0.8 & 19.8 & 92.7 & 0.0 & 14.4 \\
LF-fakeprint, Udio & 2.4 & 6.1 & 0.6 & 2.7 & 12.0 & 0.5 & 78.0 & 8.1 \\
LF-fakeprint, Udio (aug.) & 7.0 & 14.7 & 10.9 & 9.4 & 9.5 & 0.4 & 61.0 & 16.0 \\
Linear fakeprint 16 kHz (released) & 0.6 & 0.2 & 0.3 & 32.5 & 87.2 & 100.0 & 99.2 & 17.1 \\
Linear fakeprint 44.1 kHz$^\dagger$ & 0.1 & 0.1 & 0.0 & 0.0 & 100.0 & 0.0 & 0.0 & 6.2 \\
Linear fakeprint 16 kHz$^\dagger$ & 1.7 & 0.5 & 0.0 & 62.4 & 0.0 & 100.0 & 100.0 & 0.9 \\
Spectrogram CNN (Deezer) & 4.0 & 1.7 & 0.6 & 0.0 & 16.1 & 0.0 & 0.0 & 19.4 \\
BAMM CNN, clean & 0.1 & 0.1 & 0.6 & 0.0 & 1.5 & 99.9 & 0.6 & 21.7 \\
BAMM CNN, broadcast & 0.5 & 0.4 & 1.4 & 0.0 & 3.8 & 99.9 & 3.2 & 15.9 \\
SpecTTTra-$\alpha$ 5 s & 9.6 & 7.7 & 10.9 & 4.5 & 9.5 & 88.8 & 67.6 & 12.7 \\
SpecTTTra-$\beta$ 5 s & 6.1 & 6.0 & 5.7 & 3.9 & 4.4 & 81.5 & 60.0 & 7.2 \\
SpecTTTra-$\gamma$ 5 s & 3.6 & 5.6 & 5.1 & 2.5 & 3.2 & 81.2 & 54.0 & 8.9 \\
MusicDET flow$^\dagger$ & 5.5 & 9.0 & 0.9 & 94.9 & 4.7 & 87.6 & 96.2 & 24.1 \\
 
\bottomrule
\end{tabular*}
\end{minipage}
\end{minipage}\par\blocksep

\noindent\begin{minipage}{\textwidth}
\begin{minipage}[t]{491.4pt}\tcap{stab:othergen}{Share of tracks flagged (\%) for six other generators and for FakeMusicCaps, at the released threshold. The third header row gives the number of tracks. $^\dagger$\,Trained by us.}\centering\footnotesize\setlength{\tabcolsep}{5pt}
\begin{tabular*}{\linewidth}{@{\extracolsep{\fill}}lrrrrrrrr@{}}
\toprule
 & ACE- & Diff- & Diff- & Inspire- & & & All & Fake- \\
Detector model & Step & Rhythm 1 & Rhythm 2 & Music & LeVo & Mureka & six & MusicCaps \\
 & 150 & 150 & 150 & 150 & 150 & 150 & 900 & 482 \\
\midrule
LF-fakeprint, Suno v5 & 0.7 & 0.0 & 0.0 & 0.0 & 14.7 & 0.0 & 2.6 & 99.4 \\
LF-fakeprint, Suno v5 (aug.) & 11.3 & 0.0 & 3.3 & 34.0 & 20.0 & 0.0 & 11.4 & 58.3 \\
LF-fakeprint, Suno v3.5 & 61.3 & 3.3 & 27.3 & 12.0 & 28.7 & 2.7 & 22.6 & 5.6 \\
LF-fakeprint, Suno v3.5 (aug.) & 28.7 & 3.3 & 19.3 & 17.3 & 16.7 & 1.3 & 14.4 & 3.9 \\
LF-fakeprint, Udio & 3.3 & 2.0 & 25.3 & 10.7 & 4.0 & 3.3 & 8.1 & 1.0 \\
LF-fakeprint, Udio (aug.) & 10.0 & 8.0 & 51.3 & 11.3 & 10.7 & 4.7 & 16.0 & 1.7 \\
Linear fakeprint 16 kHz (released) & 40.0 & 2.7 & 2.0 & 14.7 & 28.7 & 14.7 & 17.1 & 6.6 \\
Linear fakeprint 44.1 kHz$^\dagger$ & 4.7 & 0.0 & 6.0 & 4.0 & 22.7 & 0.0 & 6.2 & 0.0 \\
Linear fakeprint 16 kHz$^\dagger$ & 0.0 & 0.0 & 1.3 & 3.3 & 0.7 & 0.0 & 0.9 & 6.6 \\
Spectrogram CNN (Deezer) & 4.7 & 33.3 & 2.0 & 74.0 & 2.0 & 0.7 & 19.4 & 50.2 \\
BAMM CNN, clean & 48.0 & 0.7 & 0.0 & 50.0 & 31.3 & 0.0 & 21.7 & 3.5 \\
BAMM CNN, broadcast & 27.3 & 2.7 & 0.0 & 41.3 & 24.0 & 0.0 & 15.9 & 2.1 \\
SpecTTTra-$\alpha$ 5 s & 5.3 & 4.7 & 8.0 & 26.0 & 25.3 & 6.7 & 12.7 & 12.7 \\
SpecTTTra-$\beta$ 5 s & 4.7 & 6.7 & 2.7 & 14.0 & 14.0 & 1.3 & 7.2 & 8.1 \\
SpecTTTra-$\gamma$ 5 s & 4.7 & 8.0 & 5.3 & 19.3 & 13.3 & 2.7 & 8.9 & 6.2 \\
MusicDET flow$^\dagger$ & 26.0 & 4.7 & 16.0 & 24.7 & 56.7 & 16.7 & 24.1 & 99.8 \\
 
\bottomrule
\end{tabular*}
\end{minipage}
\end{minipage}\par\blocksep

\subsection{Models with long inputs}
\label{supp:long}

\keepnext
\noindent\begin{minipage}{\textwidth}
\begin{minipage}[t]{491.4pt}\tcap{stab:base_b}{The five long-input models, which were run on parts of the sample. The number of tracks is given in parentheses. ``Full length'' is the instrumental Jamendo and ccMixter tracks; ``with vocals'' is the Jamendo songs with vocals, of which CLAM scored 100. Every 30\,s clip is shorter than the model input, so the released code pads it with zeros.}\centering\footnotesize\setlength{\tabcolsep}{5pt}
\begin{tabular*}{\linewidth}{@{\extracolsep{\fill}}lrrrrrr@{}}
\toprule
 & \multicolumn{4}{c}{Human tracks flagged (\%)} & \multicolumn{2}{c}{AI tracks flagged (\%)} \\
\cmidrule(lr){2-5}\cmidrule(l){6-7}
 & Full & Full length, & FMA, & MTAT, & Own Suno, & SONICS, \\
Detector model & length & with vocals & 30\,s & 29\,s & full length & 30\,s \\
\midrule
SpecTTTra-$\alpha$ 120 s & 7.3 {\scriptsize(700)} & 3.4 {\scriptsize(350)} & 96.8 {\scriptsize(400)} & 94.0 {\scriptsize(150)} & 6.0 {\scriptsize(250)} & 98.0 {\scriptsize(250)} \\
SpecTTTra-$\beta$ 120 s & 1.6 {\scriptsize(700)} & 0.6 {\scriptsize(350)} & 78.5 {\scriptsize(400)} & 68.7 {\scriptsize(150)} & 0.0 {\scriptsize(250)} & 94.4 {\scriptsize(250)} \\
SpecTTTra-$\gamma$ 120 s & 5.7 {\scriptsize(700)} & 6.6 {\scriptsize(350)} & 62.2 {\scriptsize(400)} & 55.3 {\scriptsize(150)} & 3.6 {\scriptsize(250)} & 88.4 {\scriptsize(250)} \\
SOFIA G1 (MERT) & 26.7 {\scriptsize(367)} & 10.0 {\scriptsize(350)} & 54.5 {\scriptsize(220)} & 80.6 {\scriptsize(93)} & 61.5 {\scriptsize(130)} & 96.9 {\scriptsize(130)} \\
CLAM & 15.0 {\scriptsize(300)} & 1.0 {\scriptsize(100)} & 75.3 {\scriptsize(77)} & 100.0 {\scriptsize(31)} & 40.7 {\scriptsize(150)} & 93.2 {\scriptsize(44)} \\
 
\bottomrule
\end{tabular*}
\end{minipage}
\end{minipage}\par\blocksep

\subsection{Intervals at the level of artists}
\label{supp:artists}

\keepnext
\noindent\begin{minipage}{\textwidth}
\begin{minipage}[t]{491.4pt}\tcap{stab:cluster}{Guaranteed-human tracks flagged (\%) with the 95\% binomial interval at track level and the 95\% bootstrap interval at artist level, and the rate with one track per artist. The spectrogram CNN uses the 1,567 FMA artists outside its training set. $^\dagger$\,Trained by us.}\centering\footnotesize\setlength{\tabcolsep}{5pt}
\begin{tabular*}{\linewidth}{@{\extracolsep{\fill}}lrrrr@{}}
\toprule
 & \multicolumn{2}{c}{FMA (1,945 artists)} & \multicolumn{2}{c}{Jamendo (2,124 artists)} \\
\cmidrule(lr){2-3}\cmidrule(l){4-5}
Detector model & rate [track] [artist] & one per artist & rate [track] [artist] & one per artist \\
\midrule
LF-fakeprint, Suno v5 & 1.9 [1.5, 2.4] [1.2, 2.8] & 2.4 & 1.4 [1.0, 1.8] [1.0, 1.8] & 1.6 \\
LF-fakeprint, Suno v5 (aug.) & 2.5 [2.1, 3.1] [1.9, 3.1] & 3.0 & 2.9 [2.3, 3.5] [2.3, 3.5] & 2.9 \\
LF-fakeprint, Suno v3.5 & 1.7 [1.3, 2.2] [0.8, 3.2] & 1.3 & 2.8 [2.2, 3.4] [2.2, 3.3] & 2.7 \\
LF-fakeprint, Suno v3.5 (aug.) & 2.0 [1.6, 2.5] [0.9, 3.8] & 1.2 & 1.9 [1.4, 2.4] [1.4, 2.4] & 2.0 \\
LF-fakeprint, Udio & 2.4 [1.9, 2.9] [1.2, 4.3] & 1.6 & 6.1 [5.3, 6.9] [5.2, 7.0] & 5.6 \\
LF-fakeprint, Udio (aug.) & 7.0 [6.2, 7.9] [4.6, 10.9] & 5.2 & 14.7 [13.5, 15.9] [13.1, 16.4] & 13.7 \\
Linear fakeprint 16 kHz (released) & 0.6 [0.4, 0.9] [0.4, 0.9] & 0.8 & 0.2 [0.1, 0.5] [0.1, 0.4] & 0.2 \\
Linear fakeprint 44.1 kHz$^\dagger$ & 0.1 [0.0, 0.2] [0.0, 0.1] & 0.1 & 0.1 [0.0, 0.2] [0.0, 0.1] & 0.1 \\
Linear fakeprint 16 kHz$^\dagger$ & 1.7 [1.3, 2.1] [1.3, 2.1] & 2.3 & 0.5 [0.3, 0.8] [0.3, 0.8] & 0.8 \\
Spectrogram CNN (Deezer) & 4.0 [3.3, 4.7] [2.7, 5.6] & 4.3 & 1.7 [1.3, 2.2] [1.3, 2.2] & 1.9 \\
BAMM CNN, clean & 0.1 [0.0, 0.2] [0.0, 0.1] & 0.1 & 0.1 [0.0, 0.3] [0.0, 0.3] & 0.1 \\
BAMM CNN, broadcast & 0.5 [0.3, 0.8] [0.3, 0.8] & 0.4 & 0.4 [0.2, 0.7] [0.2, 0.7] & 0.1 \\
SpecTTTra-$\alpha$ 5 s & 9.6 [8.7, 10.6] [8.6, 10.7] & 9.9 & 7.7 [6.8, 8.6] [6.8, 8.7] & 7.2 \\
SpecTTTra-$\beta$ 5 s & 6.1 [5.4, 6.9] [5.1, 7.1] & 5.4 & 6.0 [5.2, 6.8] [5.1, 6.9] & 4.9 \\
SpecTTTra-$\gamma$ 5 s & 3.6 [3.0, 4.2] [3.0, 4.2] & 3.7 & 5.6 [4.9, 6.5] [4.8, 6.5] & 4.7 \\
MusicDET flow$^\dagger$ & 5.5 [4.8, 6.3] [4.6, 6.5] & 5.7 & 9.0 [8.1, 10.0] [7.8, 10.3] & 9.1 \\
 
\bottomrule
\end{tabular*}
\end{minipage}
\end{minipage}\par\blocksep

\subsection{Songs with vocals}
\label{supp:vocals}

\keepnext
\noindent\begin{minipage}{\textwidth}
\begin{minipage}[t]{491.4pt}\tcap{stab:vocal_base}{Full-length Jamendo songs with vocals (released 2008 to 2021, one song per artist) flagged at the released threshold. The instrumental reference is the 3,434 instrumental Jamendo tracks for the first 16 rows and the full-length instrumental human tracks that the long-input models scored for the last four (700 tracks for SpecTTTra, 367 for SOFIA). $p$: Fisher's exact test after Bonferroni correction over the 20 rows; n.s.\ means not significant at 0.05. $^\dagger$\,Trained by us.}\centering\footnotesize\setlength{\tabcolsep}{5pt}
\begin{tabular}{@{}lrrrr@{}}
\toprule
 & Flagged & & Instrumental & \\
Detector model & of 350 & (\%) & reference (\%) & $p$ \\
\midrule
LF-fakeprint, Suno v5 & 1 & 0.3 & 1.4 & n.s. \\
LF-fakeprint, Suno v5 (aug.) & 3 & 0.9 & 2.9 & n.s. \\
LF-fakeprint, Suno v3.5 & 2 & 0.6 & 2.8 & n.s. \\
LF-fakeprint, Suno v3.5 (aug.) & 0 & 0.0 & 1.9 & n.s. \\
LF-fakeprint, Udio & 2 & 0.6 & 6.1 & $<$0.001 \\
LF-fakeprint, Udio (aug.) & 38 & 10.9 & 14.7 & n.s. \\
Linear fakeprint 16 kHz (released) & 1 & 0.3 & 0.2 & n.s. \\
Linear fakeprint 44.1 kHz$^\dagger$ & 0 & 0.0 & 0.1 & n.s. \\
Linear fakeprint 16 kHz$^\dagger$ & 0 & 0.0 & 0.5 & n.s. \\
Spectrogram CNN (Deezer) & 2 & 0.6 & 1.7 & n.s. \\
BAMM CNN, clean & 2 & 0.6 & 0.1 & n.s. \\
BAMM CNN, broadcast & 5 & 1.4 & 0.4 & n.s. \\
SpecTTTra-$\alpha$ 5 s & 38 & 10.9 & 7.7 & n.s. \\
SpecTTTra-$\beta$ 5 s & 20 & 5.7 & 6.0 & n.s. \\
SpecTTTra-$\gamma$ 5 s & 18 & 5.1 & 5.6 & n.s. \\
MusicDET flow$^\dagger$ & 3 & 0.9 & 9.0 & $<$0.001 \\
SpecTTTra-$\alpha$ 120 s & 12 & 3.4 & 7.3 & n.s. \\
SpecTTTra-$\beta$ 120 s & 2 & 0.6 & 1.6 & n.s. \\
SpecTTTra-$\gamma$ 120 s & 23 & 6.6 & 5.7 & n.s. \\
SOFIA G1 (MERT) & 35 & 10.0 & 26.7 & $<$0.001 \\
 
\bottomrule
\end{tabular}
\end{minipage}
\end{minipage}\par\blocksep

\section{Padding}
\label{supp:padding}

\subsection{All excerpt lengths}
\label{supp:lengths}

\keepnext
\noindent\begin{minipage}{\textwidth}
\begin{minipage}[t]{491.4pt}\tcap{stab:padding_lengths}{The padding test on the 100 human tracks of the padding set: tracks flagged for each input. ``Newly flagged'' and ``no longer flagged'' count the tracks whose verdict changes against the reference input, and $p$ is the exact McNemar test of that change. The reference is the whole track for an excerpt padded with zeros, and the padded excerpt of the same length for a repeated excerpt.}\centering\footnotesize\setlength{\tabcolsep}{5pt}
\begin{tabular*}{\linewidth}{@{\extracolsep{\fill}}llrrrr@{}}
\toprule
Model & Input & Flagged & Newly flagged & No longer flagged & $p$ \\
\midrule
SpecTTTra-$\alpha$ 120\,s & whole track & 6 & -- & -- & -- \\
 & 110\,s excerpt, zeros & 4 & 1 & 3 & 0.625 \\
 & 90\,s excerpt, zeros & 8 & 5 & 3 & 0.727 \\
 & 60\,s excerpt, zeros & 58 & 55 & 3 & $<$0.001 \\
 & 30\,s excerpt, zeros & 97 & 92 & 1 & $<$0.001 \\
 & 30\,s excerpt, repeated & 13 & 0 & 84 & $<$0.001 \\
\addlinespace[2pt]
SpecTTTra-$\beta$ 120\,s & whole track & 2 & -- & -- & -- \\
 & 110\,s excerpt, zeros & 5 & 3 & 0 & 0.250 \\
 & 90\,s excerpt, zeros & 19 & 17 & 0 & $<$0.001 \\
 & 60\,s excerpt, zeros & 51 & 49 & 0 & $<$0.001 \\
 & 30\,s excerpt, zeros & 84 & 82 & 0 & $<$0.001 \\
 & 30\,s excerpt, repeated & 2 & 0 & 82 & $<$0.001 \\
\addlinespace[2pt]
SpecTTTra-$\gamma$ 120\,s & whole track & 7 & -- & -- & -- \\
 & 110\,s excerpt, zeros & 4 & 2 & 5 & 0.453 \\
 & 90\,s excerpt, zeros & 15 & 11 & 3 & 0.057 \\
 & 60\,s excerpt, zeros & 43 & 37 & 1 & $<$0.001 \\
 & 30\,s excerpt, zeros & 63 & 57 & 1 & $<$0.001 \\
 & 30\,s excerpt, repeated & 6 & 2 & 59 & $<$0.001 \\
\addlinespace[2pt]
CLAM & 90\,s excerpt, fills the input & 15 & -- & -- & -- \\
 & 60\,s excerpt, zeros & 42 & 29 & 2 & $<$0.001 \\
 & 60\,s excerpt, repeated & 16 & 1 & 27 & $<$0.001 \\
 & 30\,s excerpt, zeros & 92 & 77 & 0 & $<$0.001 \\
 & 30\,s excerpt, repeated & 20 & 0 & 72 & $<$0.001 \\
\addlinespace[2pt]
SOFIA G1 & whole track (centre 40\,s) & 27 & -- & -- & -- \\
 & 30\,s excerpt, zeros & 69 & 43 & 1 & $<$0.001 \\
 & 30\,s excerpt, repeated & 31 & 0 & 38 & $<$0.001 \\
 & 20\,s excerpt, zeros & 61 & 37 & 3 & $<$0.001 \\
 & 20\,s excerpt, repeated & 35 & 3 & 29 & $<$0.001 \\
 
\bottomrule
\end{tabular*}
\end{minipage}
\end{minipage}\par\blocksep

\noindent\begin{minipage}{\textwidth}
\begin{minipage}[t]{491.4pt}\tcap{stab:padding}{Number of tracks flagged out of 100. ``Full input'' is the whole track under the released protocol; for CLAM it is a 90\,s excerpt, which needs no padding. ``Zeros'' is the released protocol for a 30\,s file. ``Noise'' is white noise at $-60$\,dB in place of the zeros.}\centering\footnotesize\setlength{\tabcolsep}{5pt}
\begin{tabular*}{\linewidth}{@{\extracolsep{\fill}}lrrrrrrr@{}}
\toprule
 & \multicolumn{4}{c}{100 human tracks} & \multicolumn{3}{c}{100 Suno tracks} \\
\cmidrule(lr){2-5}\cmidrule(l){6-8}
 & Full & \multicolumn{3}{c}{30\,s excerpt, input filled with} & Full & \multicolumn{2}{c}{30\,s excerpt, filled with} \\
\cmidrule(lr){3-5}\cmidrule(l){7-8}
Detector (input length) & input & zeros & noise & repetition & input & zeros & repetition \\
\midrule
SpecTTTra-$\alpha$ (120 s) & 6 & 97 & 97 & 13 & 7 & 99 & 13 \\
SpecTTTra-$\beta$ (120 s) & 2 & 84 & 84 & 2 & 0 & 84 & 3 \\
SpecTTTra-$\gamma$ (120 s) & 7 & 63 & 63 & 6 & 4 & 69 & 5 \\
CLAM (90 s) & 15 & 92 & 36 & 20 & 36 & 98 & 25 \\
SOFIA G1 (40 s) & 27 & 69 & 37 & 31 & 63 & 88 & 64 \\
 
\bottomrule
\end{tabular*}
\end{minipage}
\end{minipage}\par\blocksep

\subsection{Other human music}
\label{supp:othermusic}

\keepnext
\noindent\begin{minipage}{\textwidth}
\begin{minipage}[t]{235.7pt}\tcap{stab:padding_vocal}{Padding test on full-length human songs with vocals (Jamendo, released 2008 to 2021, one song per artist): number of songs flagged. Conditions as in \cref{stab:padding}.}\centering\footnotesize\setlength{\tabcolsep}{3.5pt}
\begin{tabular*}{\linewidth}{@{\extracolsep{\fill}}lrrrr@{}}
\toprule
 & & Full & \multicolumn{2}{c}{30\,s excerpt, input filled with} \\
\cmidrule(l){4-5}
Detector (input length) & Songs & input & zeros & repetition \\
\midrule
SpecTTTra-$\alpha$ (120 s) & 100 & 4 & 100 & 3 \\
SpecTTTra-$\beta$ (120 s) & 100 & 2 & 94 & 3 \\
SpecTTTra-$\gamma$ (120 s) & 100 & 7 & 91 & 4 \\
CLAM (90 s) & 100 & 1 & 79 & 0 \\
SOFIA G1 (40 s) & 100 & 9 & 70 & 18 \\
 
\bottomrule
\end{tabular*}
\end{minipage}\hfill \begin{minipage}[t]{235.7pt}\tcap{stab:fma_unpadded}{30\,s FMA clips flagged by the long-input detectors with the released padding with zeros and with the clip repeated to fill the input: count and percentage.}\centering\footnotesize\setlength{\tabcolsep}{3.5pt}
\begin{tabular*}{\linewidth}{@{\extracolsep{\fill}}lrrr@{}}
\toprule
Detector model & FMA clips & Zero-padded (released) & Repeated \\
\midrule
SpecTTTra-$\alpha$ 120 s & 200 & 192 (96.0) & 29 (14.5) \\
SpecTTTra-$\beta$ 120 s & 200 & 158 (79.0) & 6 (3.0) \\
SpecTTTra-$\gamma$ 120 s & 200 & 125 (62.5) & 6 (3.0) \\
SOFIA G1 (MERT) & 116 & 71 (61.2) & 19 (16.4) \\
CLAM & 77 & 58 (75.3) & 11 (14.3) \\
 
\bottomrule
\end{tabular*}
\end{minipage}
\end{minipage}\par\blocksep

\noindent\begin{minipage}{\textwidth}
\begin{minipage}[t]{491.4pt}\tcap{stab:padding_pooled}{The padding effect pooled over the human sets that carry both conditions for 30\,s of audio: the padding set (100 tracks), the songs with vocals (100) and FMA clips (200 for SpecTTTra, 116 for SOFIA G1, 77 for CLAM). Count and percentage of excerpts flagged.}\centering\footnotesize\setlength{\tabcolsep}{5pt}
\begin{tabular}{@{}lrrr@{}}
\toprule
Detector model & Excerpts & Zero-padded (released) & Repeated \\
\midrule
SpecTTTra-$\alpha$ 120 s & 400 & 389 (97.2) & 45 (11.2) \\
SpecTTTra-$\beta$ 120 s & 400 & 336 (84.0) & 11 (2.8) \\
SpecTTTra-$\gamma$ 120 s & 400 & 279 (69.8) & 16 (4.0) \\
SOFIA G1 (MERT) & 316 & 210 (66.5) & 68 (21.5) \\
CLAM & 277 & 229 (82.7) & 31 (11.2) \\
 
\bottomrule
\end{tabular}
\end{minipage}
\end{minipage}\par\blocksep

\subsection{Without a threshold}
\label{supp:tfree}

\keepnext
\noindent\begin{minipage}{\textwidth}
\begin{minipage}[t]{491.4pt}\tcap{stab:padding_tfree}{The padding effect without a threshold, on the 100 human tracks of the padding set and 30\,s excerpts. ``Median score'' is the median output for the whole track, the excerpt padded with zeros and the repeated excerpt. ``Higher'' is the number of tracks whose excerpt padded with zeros scores above the whole track. ``AUROC against whole'' measures how well the score separates padded or repeated excerpts from the whole versions of the same tracks; 0.5 means no separation. ``Above P95'' is the share of excerpts above the 95th percentile of the whole-track scores. The last two columns give the AUROC of 100 Suno tracks against the 100 human tracks, for whole tracks and for excerpts padded with zeros.}\centering\footnotesize\setlength{\tabcolsep}{5pt}
\begin{tabular*}{\linewidth}{@{\extracolsep{\fill}}lrrrrrrrrrr@{}}
\toprule
 & \multicolumn{3}{c}{Median score} & Higher & \multicolumn{2}{c}{AUROC against whole} & \multicolumn{2}{c}{Above P95 (\%)} & \multicolumn{2}{c}{AUROC Suno / human} \\
\cmidrule(lr){2-4}\cmidrule(lr){6-7}\cmidrule(lr){8-9}\cmidrule(l){10-11}
Detector model & whole & zeros & rep. & (of 100) & zeros & rep. & zeros & rep. & whole & zeros \\
\midrule
SpecTTTra-$\alpha$ 120 s & 0.07 & 0.95 & 0.09 & 98 & 0.99 & 0.59 & 89 & 7 & 0.58 & 0.52 \\
SpecTTTra-$\beta$ 120 s & 0.01 & 0.77 & 0.01 & 98 & 0.98 & 0.57 & 90 & 7 & 0.44 & 0.48 \\
SpecTTTra-$\gamma$ 120 s & 0.05 & 0.54 & 0.06 & 95 & 0.92 & 0.51 & 57 & 6 & 0.48 & 0.50 \\
SOFIA G1 (MERT) & 0.22 & 0.70 & 0.28 & 94 & 0.74 & 0.51 & 20 & 7 & 0.74 & 0.71 \\
CLAM & 0.00 & 1.00 & 0.00 & 95 & 0.94 & 0.48 & 67 & 1 & 0.74 & 0.70 \\
 
\bottomrule
\end{tabular*}
\end{minipage}
\end{minipage}\par\blocksep

\subsection{CLAM under other ways of forming batches}
\label{supp:clambatch}

\keepnext
\noindent\begin{minipage}{\textwidth}
\begin{minipage}[t]{491.4pt}\tcap{stab:clam_batch}{CLAM under five batch protocols on the three padding sets. ``Whole'' is the first 90\,s of the track, which fills the model input. With context tracks, each recording is scored in 21 batches of 16 and counts as flagged when it is flagged in the majority; the second row of each block is the one used in the main paper. In the fourth row a batch holds 16 recordings of the same set and condition, in 21 random groupings.}\centering\footnotesize\setlength{\tabcolsep}{5pt}
\begin{tabular*}{\linewidth}{@{\extracolsep{\fill}}lrrr@{}}
\toprule
 & \multicolumn{3}{c}{Tracks flagged of 100} \\
\cmidrule(l){2-4}
Batch protocol & whole & 30\,s, zeros & 30\,s, repeated \\
\midrule
\multicolumn{4}{@{}l}{\emph{Human padding set} (100 tracks)} \\
\quad Alone in the batch & 85 & 100 & 92 \\
\quad With 15 human context tracks & 15 & 92 & 20 \\
\quad With 15 human and generated context tracks & 14 & 92 & 22 \\
\quad 16 recordings of the same condition & 17 & 100 & 24 \\
\quad Batches of 64 in identifier order (versions 1 to 5) & 14 & 92 & 27 \\
\addlinespace[2pt]
\multicolumn{4}{@{}l}{\emph{Songs with vocals} (100 tracks)} \\
\quad Alone in the batch & 67 & 100 & 77 \\
\quad With 15 human context tracks & 1 & 79 & 0 \\
\quad With 15 human and generated context tracks & 1 & 77 & 0 \\
\quad 16 recordings of the same condition & 1 & 100 & 0 \\
\quad Batches of 64 in identifier order (versions 1 to 5) & 2 & 74 & 0 \\
\addlinespace[2pt]
\multicolumn{4}{@{}l}{\emph{Own Suno tracks} (100 tracks)} \\
\quad Alone in the batch & 87 & 100 & 93 \\
\quad With 15 human context tracks & 36 & 98 & 25 \\
\quad With 15 human and generated context tracks & 35 & 98 & 23 \\
\quad 16 recordings of the same condition & 36 & 100 & 30 \\
\quad Batches of 64 in identifier order (versions 1 to 5) & 29 & 98 & 31 \\
 
\bottomrule
\end{tabular*}
\end{minipage}
\end{minipage}\par\blocksep

\subsection{Noise in place of the zeros, and inputs without music}
\label{supp:noise}

\keepnext
\noindent\begin{minipage}{\textwidth}
\begin{minipage}[t]{491.4pt}\tcap{stab:noise_levels}{Top: human tracks flagged by the 120\,s SpecTTTra models, out of 100, when the rest of the input is zeros, white noise at two levels relative to the RMS of the excerpt, or the excerpt repeated; the last column is the share of mel bins in the padded part at the 80\,dB floor, for one track. With noise at $-60$\,dB (\cref{stab:padding}) that share is 65\%. Bottom: output of the released models for an input of digital silence and of white noise.}\centering\footnotesize\setlength{\tabcolsep}{5pt}
\begin{tabular}{@{}lrrrr@{}}
\toprule
Rest of the 120\,s input after 30\,s of audio & $\alpha$ & $\beta$ & $\gamma$ & Bins at the floor (\%) \\
\midrule
Zeros (released) & 97 & 84 & 63 & 100 \\
White noise at $-40$\,dB & 100 & 61 & 5 & 0 \\
White noise at $-20$\,dB & 100 & 49 & 3 & 0 \\
Excerpt repeated & 13 & 2 & 6 & -- \\
 
\bottomrule
\end{tabular}

\vspace{6pt}
\begin{tabular}{@{}lrrrrrr@{}}
\toprule
 & \multicolumn{3}{c}{120\,s models} & \multicolumn{3}{c}{5\,s models} \\
\cmidrule(lr){2-4}\cmidrule(l){5-7}
Input without music & $\alpha$ & $\beta$ & $\gamma$ & $\alpha$ & $\beta$ & $\gamma$ \\
\midrule
Digital silence & 0.81 & 0.75 & 0.65 & 0.03 & 0.05 & 0.10 \\
White noise & 0.91 & 0.55 & 0.26 & 0.42 & 0.18 & 0.20 \\
 
\bottomrule
\end{tabular}
\end{minipage}
\end{minipage}\par\blocksep

\subsection{Mechanism}
\label{supp:mechanism}

\keepnext
\noindent\begin{minipage}{\textwidth}
\begin{minipage}[t]{491.4pt}\tcap{stab:mechanism}{Human tracks flagged by the 120\,s SpecTTTra models, out of 100, when the position of the zeros or the normalisation of the mel spectrogram is changed. ``Statistics'': the mean and standard deviation that the preprocessing subtracts and divides by. The row with a quarter-filled input uses the whole track, with the statistics that the same music would have if it filled a quarter of the input. In the last two rows the padded frames are set to the mean after normalisation.}\centering\footnotesize\setlength{\tabcolsep}{5pt}
\begin{tabular*}{\linewidth}{@{\extracolsep{\fill}}lrrr@{}}
\toprule
Input and statistics (30\,s of audio in the 120\,s input unless ``whole track'') & $\alpha$ & $\beta$ & $\gamma$ \\
\midrule
Whole track, no padding & 6 & 2 & 7 \\
Excerpt repeated & 13 & 2 & 6 \\
\addlinespace[2pt]
\multicolumn{4}{@{}l}{\emph{Released statistics (mean and standard deviation of the whole input)}} \\
\quad zeros after the excerpt (released protocol) & 97 & 84 & 63 \\
\quad zeros before the excerpt & 97 & 16 & 70 \\
\quad zeros on both sides & 71 & 2 & 7 \\
\addlinespace[2pt]
\multicolumn{4}{@{}l}{\emph{Statistics from the audio frames only}} \\
\quad zeros after the excerpt & 15 & 3 & 13 \\
\quad zeros before the excerpt & 12 & 0 & 13 \\
\quad zeros on both sides & 6 & 1 & 12 \\
\addlinespace[2pt]
Whole track; statistics of a quarter-filled input & 81 & 70 & 10 \\
Zeros after; released statistics, padded frames set to the mean & 0 & 59 & 100 \\
Zeros after; audio statistics, padded frames set to the mean & 7 & 90 & 100 \\
 
\bottomrule
\end{tabular*}
\end{minipage}
\end{minipage}\par\blocksep

\noindent\begin{minipage}{\textwidth}
\begin{minipage}[t]{491.4pt}\tcap{stab:silence}{Silence in generated songs of the SONICS training set and in full-length human tracks. A frame is silent when its level is 60\,dB or more below the 95th percentile of the file. The human songs of SONICS are distributed as links and were not available. Songs shorter than 120\,s, which the training code pads, are 0.8\% of the generated (286 of 34,023) and 2.5\% of the human training songs (802 of 32,686).}\centering\footnotesize\setlength{\tabcolsep}{5pt}
\begin{tabular*}{\linewidth}{@{\extracolsep{\fill}}lrrrrrr@{}}
\toprule
 & & \multicolumn{3}{c}{Silence at the end (\%)} & Start & Silent \\
\cmidrule(lr){3-5}
Files & $n$ & $\ge$0.5\,s & $\ge$1\,s & $\ge$3\,s & $\ge$1\,s (\%) & frames (\%) \\
\midrule
SONICS generated songs, training set (random sample) & 400 & 0.5 & 0.0 & 0.0 & 9.8 & 0.1 \\
Human tracks of the padding set, whole files & 100 & 53.0 & 38.0 & 20.0 & 11.0 & 0.9 \\
 
\bottomrule
\end{tabular*}
\end{minipage}
\end{minipage}\par\blocksep

\subsection{Generated songs that the models detect at full length}
\label{supp:detectable}

\keepnext
\noindent\begin{minipage}{\textwidth}
\begin{minipage}[t]{491.4pt}\tcap{stab:detectable}{The padding test with generated songs that the 120\,s SpecTTTra models detect at full length (official SONICS test songs of 120\,s or more, cut to 30\,s), against the 100 human tracks of the padding set. AUROC: generated against human excerpts under the same condition. Masked normalisation: zeros appended, mean and standard deviation of the mel spectrogram from the audio frames.}\centering\footnotesize\setlength{\tabcolsep}{5pt}
\begin{tabular*}{\linewidth}{@{\extracolsep{\fill}}llccc@{}}
\toprule
 & & Human flagged & Generated flagged & AUROC \\
Condition & Generated songs & of 100 ($\alpha$, $\beta$, $\gamma$) & ($\alpha$, $\beta$, $\gamma$) & ($\alpha$, $\beta$, $\gamma$) \\
\midrule
30 s, zeros & All three groups (180) & 97, 84, 63 & 180, 179, 172 & 0.84, 0.81, 0.89 \\
 & Suno v3.5 (60) & 97, 84, 63 & 60, 60, 60 & 0.94, 0.92, 0.99 \\
 & Suno v3 (60) & 97, 84, 63 & 60, 60, 60 & 0.92, 0.91, 0.98 \\
 & Udio 130 (60) & 97, 84, 63 & 60, 59, 52 & 0.64, 0.58, 0.69 \\
30 s, repeated & All three groups (180) & 13, 2, 6 & 168, 156, 158 & 0.97, 0.98, 0.97 \\
 & Suno v3.5 (60) & 13, 2, 6 & 59, 59, 60 & 0.99, 1.00, 1.00 \\
 & Suno v3 (60) & 13, 2, 6 & 56, 58, 60 & 0.97, 1.00, 1.00 \\
 & Udio 130 (60) & 13, 2, 6 & 53, 39, 38 & 0.94, 0.93, 0.92 \\
30 s, zeros, masked normalisation & All three groups (180) & 15, 3, 13 & 118, 132, 142 & 0.70, 0.90, 0.89 \\
 & Suno v3.5 (60) & 15, 3, 13 & 60, 59, 60 & 1.00, 1.00, 1.00 \\
 & Suno v3 (60) & 15, 3, 13 & 58, 59, 60 & 0.97, 1.00, 1.00 \\
 & Udio 130 (60) & 15, 3, 13 & 0, 14, 22 & 0.13, 0.70, 0.66 \\
 
\bottomrule
\end{tabular*}
\end{minipage}
\end{minipage}\par\blocksep

\section{The benchmark}
\label{supp:benchmark}

\subsection{Composition of the benchmark}
\label{supp:split}

\keepnext
\noindent\begin{minipage}{\textwidth}
\begin{minipage}[t]{491.4pt}\tcap{stab:sonics_split}{Generated songs of SONICS by generator, from the released metadata.}\centering\footnotesize\setlength{\tabcolsep}{5pt}
\begin{tabular}{@{}lrrrr@{}}
\toprule
 & \multicolumn{2}{c}{Training split} & \multicolumn{2}{c}{Test split} \\
\cmidrule(lr){2-3}\cmidrule(l){4-5}
Generator & songs & under 120\,s & songs & under 120\,s \\
\midrule
Suno v2 & 0 & -- & 1,759 & 1,759 \\
Suno v3 & 0 & -- & 3,637 & 801 \\
Suno v3.5 & 17,195 & 286 & 1,590 & 29 \\
Udio 32 & 0 & -- & 4,173 & 4,173 \\
Udio 130 & 16,828 & 0 & 1,619 & 0 \\
 
\bottomrule
\end{tabular}
\end{minipage}
\end{minipage}\par\blocksep

\subsection{Random sample of the test set}
\label{supp:random}

\keepnext
\noindent\begin{minipage}{\textwidth}
\begin{minipage}[t]{491.4pt}\tcap{stab:agg}{SpecTTTra on a simple random sample of 600 generated songs of the official SONICS test set, under the released protocol and four ways of scoring without padding, for the whole sample, by length and by generator. The first three protocols use the 120\,s models. Weighted: each group of songs (by generator and by length) counts with its share of the full test set; with 95\% intervals.}\centering\footnotesize\setlength{\tabcolsep}{5pt}
\begin{tabular*}{\linewidth}{@{\extracolsep{\fill}}llrrrrrrrrrr@{}}
\toprule
 & & \multicolumn{3}{c}{Detected} & \multicolumn{3}{c}{Detected (\%)} & \multicolumn{3}{c}{Weighted (\%)} & \\
\cmidrule(lr){3-5}\cmidrule(lr){6-8}\cmidrule(lr){9-11}
Protocol & Songs & $\alpha$ & $\beta$ & $\gamma$ & $\alpha$ & $\beta$ & $\gamma$ & $\alpha$ & $\beta$ & $\gamma$ & $n$ \\
\midrule
Zeros (released) & All & 549 & 505 & 464 & 91.5 & 84.2 & 77.3 & 91.5 $\pm$ 1.9 & 85.7 $\pm$ 2.4 & 80.0 $\pm$ 2.2 & 600 \\
 & Under 120 s & 300 & 252 & 209 & 87.0 & 73.0 & 60.6 & 86.0 $\pm$ 3.2 & 73.7 $\pm$ 4.4 & 62.2 $\pm$ 4.2 & 345 \\
 & 120 s or more & 249 & 253 & 255 & 97.6 & 99.2 & 100.0 & 97.7 $\pm$ 1.8 & 99.2 $\pm$ 1.1 & 100.0 $\pm$ 0.0 & 255 \\
 & Suno v2 & 45 & 68 & 78 & 54.9 & 82.9 & 95.1 & -- & -- & -- & 82 \\
 & Suno v3 & 153 & 157 & 159 & 96.2 & 98.7 & 100.0 & -- & -- & -- & 159 \\
 & Suno v3.5 & 61 & 61 & 61 & 100.0 & 100.0 & 100.0 & -- & -- & -- & 61 \\
 & Udio 32 & 215 & 144 & 91 & 96.4 & 64.6 & 40.8 & -- & -- & -- & 223 \\
 & Udio 130 & 75 & 75 & 75 & 100.0 & 100.0 & 100.0 & -- & -- & -- & 75 \\
\addlinespace[2pt]
Audio repeated & All & 309 & 310 & 381 & 51.5 & 51.7 & 63.5 & 55.8 $\pm$ 1.6 & 55.8 $\pm$ 1.3 & 67.3 $\pm$ 2.1 & 600 \\
 & Under 120 s & 60 & 57 & 126 & 17.4 & 16.5 & 36.5 & 18.5 $\pm$ 2.6 & 17.2 $\pm$ 2.3 & 38.3 $\pm$ 3.9 & 345 \\
 & 120 s or more & 249 & 253 & 255 & 97.6 & 99.2 & 100.0 & 97.7 $\pm$ 1.8 & 99.2 $\pm$ 1.1 & 100.0 $\pm$ 0.0 & 255 \\
 & Suno v2 & 17 & 6 & 54 & 20.7 & 7.3 & 65.9 & -- & -- & -- & 82 \\
 & Suno v3 & 152 & 157 & 159 & 95.6 & 98.7 & 100.0 & -- & -- & -- & 159 \\
 & Suno v3.5 & 61 & 61 & 61 & 100.0 & 100.0 & 100.0 & -- & -- & -- & 61 \\
 & Udio 32 & 4 & 11 & 32 & 1.8 & 4.9 & 14.3 & -- & -- & -- & 223 \\
 & Udio 130 & 75 & 75 & 75 & 100.0 & 100.0 & 100.0 & -- & -- & -- & 75 \\

\bottomrule
\end{tabular*}\par\vspace{3pt}{\raggedleft\itshape continued on the next page\par}
\end{minipage}
\end{minipage}\par\blocksep
\noindent\begin{minipage}{\textwidth}
\begin{minipage}[t]{491.4pt}\tcapcont\centering\footnotesize\setlength{\tabcolsep}{5pt}
\begin{tabular*}{\linewidth}{@{\extracolsep{\fill}}llrrrrrrrrrr@{}}
\toprule
 & & \multicolumn{3}{c}{Detected} & \multicolumn{3}{c}{Detected (\%)} & \multicolumn{3}{c}{Weighted (\%)} & \\
\cmidrule(lr){3-5}\cmidrule(lr){6-8}\cmidrule(lr){9-11}
Protocol & Songs & $\alpha$ & $\beta$ & $\gamma$ & $\alpha$ & $\beta$ & $\gamma$ & $\alpha$ & $\beta$ & $\gamma$ & $n$ \\
\midrule
Masked normalisation & All & 307 & 310 & 407 & 51.2 & 51.7 & 67.8 & 55.4 $\pm$ 1.6 & 55.9 $\pm$ 1.3 & 71.3 $\pm$ 2.2 & 600 \\
 & Under 120 s & 58 & 57 & 152 & 16.8 & 16.5 & 44.1 & 17.8 $\pm$ 2.5 & 17.3 $\pm$ 2.3 & 45.9 $\pm$ 4.1 & 345 \\
 & 120 s or more & 249 & 253 & 255 & 97.6 & 99.2 & 100.0 & 97.7 $\pm$ 1.8 & 99.2 $\pm$ 1.1 & 100.0 $\pm$ 0.0 & 255 \\
 & Suno v2 & 13 & 8 & 64 & 15.9 & 9.8 & 78.0 & -- & -- & -- & 82 \\
 & Suno v3 & 152 & 157 & 159 & 95.6 & 98.7 & 100.0 & -- & -- & -- & 159 \\
 & Suno v3.5 & 61 & 61 & 61 & 100.0 & 100.0 & 100.0 & -- & -- & -- & 61 \\
 & Udio 32 & 6 & 9 & 48 & 2.7 & 4.0 & 21.5 & -- & -- & -- & 223 \\
 & Udio 130 & 75 & 75 & 75 & 100.0 & 100.0 & 100.0 & -- & -- & -- & 75 \\
\addlinespace[2pt]
5\,s model, one crop & All & 385 & 342 & 342 & 64.2 & 57.0 & 57.0 & 67.7 $\pm$ 2.3 & 61.0 $\pm$ 2.0 & 61.1 $\pm$ 1.9 & 600 \\
 & Under 120 s & 132 & 90 & 89 & 38.3 & 26.1 & 25.8 & 39.7 $\pm$ 4.2 & 27.3 $\pm$ 3.7 & 27.1 $\pm$ 3.5 & 345 \\
 & 120 s or more & 253 & 252 & 253 & 99.2 & 98.8 & 99.2 & 99.3 $\pm$ 1.0 & 98.9 $\pm$ 1.3 & 99.3 $\pm$ 1.0 & 255 \\
 & Suno v2 & 49 & 29 & 32 & 59.8 & 35.4 & 39.0 & -- & -- & -- & 82 \\
 & Suno v3 & 158 & 156 & 158 & 99.4 & 98.1 & 99.4 & -- & -- & -- & 159 \\
 & Suno v3.5 & 61 & 61 & 61 & 100.0 & 100.0 & 100.0 & -- & -- & -- & 61 \\
 & Udio 32 & 43 & 22 & 17 & 19.3 & 9.9 & 7.6 & -- & -- & -- & 223 \\
 & Udio 130 & 74 & 74 & 74 & 98.7 & 98.7 & 98.7 & -- & -- & -- & 75 \\
\addlinespace[2pt]
5\,s model, windows averaged & All & 391 & 344 & 334 & 65.2 & 57.3 & 55.7 & 68.8 $\pm$ 2.2 & 61.2 $\pm$ 1.9 & 60.0 $\pm$ 1.6 & 600 \\
 & Under 120 s & 136 & 89 & 79 & 39.4 & 25.8 & 22.9 & 41.1 $\pm$ 4.1 & 26.7 $\pm$ 3.6 & 24.4 $\pm$ 3.1 & 345 \\
 & 120 s or more & 255 & 255 & 255 & 100.0 & 100.0 & 100.0 & 100.0 $\pm$ 0.0 & 100.0 $\pm$ 0.0 & 100.0 $\pm$ 0.0 & 255 \\
 & Suno v2 & 55 & 22 & 32 & 67.1 & 26.8 & 39.0 & -- & -- & -- & 82 \\
 & Suno v3 & 159 & 159 & 159 & 100.0 & 100.0 & 100.0 & -- & -- & -- & 159 \\
 & Suno v3.5 & 61 & 61 & 61 & 100.0 & 100.0 & 100.0 & -- & -- & -- & 61 \\
 & Udio 32 & 41 & 27 & 7 & 18.4 & 12.1 & 3.1 & -- & -- & -- & 223 \\
 & Udio 130 & 75 & 75 & 75 & 100.0 & 100.0 & 100.0 & -- & -- & -- & 75 \\
\bottomrule
\end{tabular*}
\end{minipage}
\end{minipage}\par\blocksep

\noindent\begin{minipage}{\textwidth}
\begin{minipage}[t]{491.4pt}\tcap{stab:repro}{Published detection rates of the SpecTTTra models \cite{rahman2025sonics} and ours under the released protocol. Ours: the random sample of 600, weighted for the test set and raw by generator (223, 82, 159, 61 and 75 songs).}\centering\footnotesize\setlength{\tabcolsep}{5pt}
\begin{tabular*}{\linewidth}{@{\extracolsep{\fill}}lrrrrrrrrrrrr@{}}
\toprule
 & \multicolumn{2}{c}{Test split} & \multicolumn{2}{c}{Udio 32} & \multicolumn{2}{c}{Suno v2} & \multicolumn{2}{c}{Suno v3} & \multicolumn{2}{c}{Suno v3.5} & \multicolumn{2}{c}{Udio 130} \\
\cmidrule(lr){2-3}\cmidrule(lr){4-5}\cmidrule(lr){6-7}\cmidrule(lr){8-9}\cmidrule(lr){10-11}\cmidrule(l){12-13}
Model & publ. & ours & publ. & ours & publ. & ours & publ. & ours & publ. & ours & publ. & ours \\
\midrule
SpecTTTra-$\alpha$, 120\,s & 0.96 & 0.92 & 0.96 & 0.96 & 0.78 & 0.55 & 0.99 & 0.96 & 1.00 & 1.00 & 1.00 & 1.00 \\
SpecTTTra-$\beta$, 120\,s & 0.86 & 0.86 & 0.62 & 0.65 & 0.87 & 0.83 & 0.99 & 0.99 & 1.00 & 1.00 & 0.99 & 1.00 \\
SpecTTTra-$\gamma$, 120\,s & 0.79 & 0.80 & 0.37 & 0.41 & 0.98 & 0.95 & 0.99 & 1.00 & 1.00 & 1.00 & 1.00 & 1.00 \\
SpecTTTra-$\alpha$, 5\,s & 0.71 & 0.68 & 0.26 & 0.19 & 0.68 & 0.60 & 0.99 & 0.99 & 0.99 & 1.00 & 0.99 & 0.99 \\
SpecTTTra-$\beta$, 5\,s & 0.69 & 0.61 & 0.18 & 0.10 & 0.61 & 0.35 & 0.98 & 0.98 & 0.99 & 1.00 & 0.99 & 0.99 \\
SpecTTTra-$\gamma$, 5\,s & 0.63 & 0.61 & 0.10 & 0.08 & 0.51 & 0.39 & 0.98 & 0.99 & 0.99 & 1.00 & 0.99 & 0.99 \\
 
\bottomrule
\end{tabular*}
\end{minipage}
\end{minipage}\par\blocksep

\subsection{Results by generator}
\label{supp:bygenerator}

\keepnext
\noindent\begin{minipage}{\textwidth}
{\centering
\includegraphics[width=\textwidth]{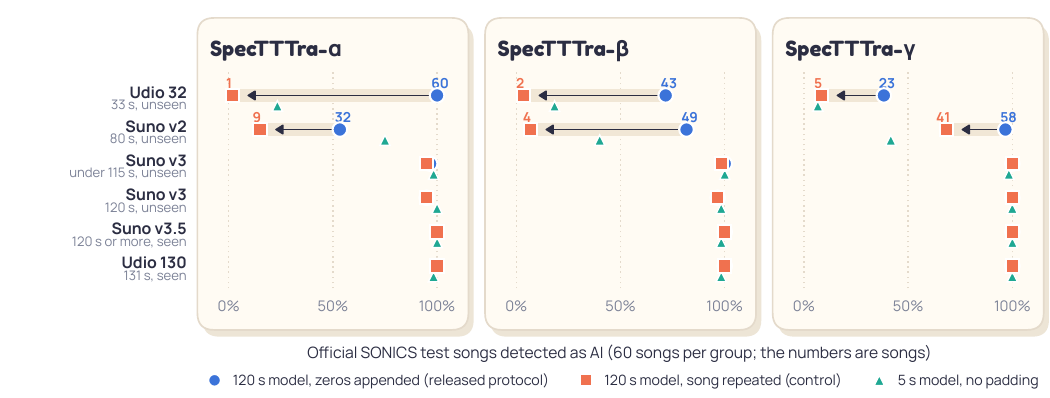}
\par}\fcap{sfig:sonics}{Detection of official SONICS test songs, 60 per generator group, by the SpecTTTra models. Circles: 120\,s model with the released padding with zeros. Squares: 120\,s model with the song repeated to fill the input. Triangles: 5\,s model, which needs no padding. The labels give the median song length and whether the generator was in the training data. The axis is the share of the 60 songs, and the printed numbers are song counts.}
\end{minipage}\par\blocksep

\noindent\begin{minipage}{\textwidth}
\begin{minipage}[t]{491.4pt}\tcap{stab:sonics_official}{Official SONICS test songs detected, out of 60 per group. ``Zeros'' is the 120\,s model under the released protocol, ``rep.'' is the 120\,s model with the song repeated to fill the input, and ``5\,s'' is the 5\,s model. ``Audio in input'' is the median share of the 120\,s input that the song fills.}\centering\footnotesize\setlength{\tabcolsep}{5pt}
\begin{tabular*}{\linewidth}{@{\extracolsep{\fill}}lrrrrrrrrrr@{}}
\toprule
 & Audio in & \multicolumn{3}{c}{SpecTTTra-$\alpha$} & \multicolumn{3}{c}{SpecTTTra-$\beta$} & \multicolumn{3}{c}{SpecTTTra-$\gamma$} \\
\cmidrule(lr){3-5}\cmidrule(lr){6-8}\cmidrule(l){9-11}
Generator group, median length & input (\%) & zeros & rep. & 5\,s & zeros & rep. & 5\,s & zeros & rep. & 5\,s \\
\midrule
Udio 32 (unseen), 32.9 s & 27 & 60 & 1 & 14 & 43 & 2 & 11 & 23 & 5 & 4 \\
Suno v2 (unseen), 80.1 s & 67 & 32 & 9 & 45 & 49 & 4 & 24 & 58 & 41 & 25 \\
Suno v3 (unseen), under 115 s & 88 & 58 & 57 & 59 & 60 & 59 & 60 & 60 & 60 & 59 \\
Suno v3 (unseen), 120 s & 100 & 57 & 57 & 60 & 58 & 58 & 59 & 60 & 60 & 60 \\
Suno v3.5 (seen), 120 s or more & 100 & 60 & 60 & 60 & 60 & 60 & 59 & 60 & 60 & 60 \\
Udio 130 (seen), 131.2 s & 100 & 60 & 60 & 59 & 60 & 60 & 59 & 60 & 60 & 60 \\
 
\bottomrule
\end{tabular*}
\end{minipage}
\end{minipage}\par\blocksep

\subsection{Human songs of the same length}
\label{supp:lm}

\keepnext
\noindent\begin{minipage}{\textwidth}
\begin{minipage}[t]{491.4pt}\tcap{stab:lm}{Short generated songs of two generators that are absent from the SONICS training data (from the random sample of the test set), compared with human music of the same length that is scored in the same way. First human set: the 350 Jamendo songs with vocals, cut to the same length and stored in the file format of the SONICS generated songs (mono MP3, 16\,kHz, 38\,kbps on average). Second human set: the 100 instrumental tracks of the padding set in their original format. ``Flagged'' is a number of tracks. AUROC: the share of pairs of one generated and one human track in which the generated track has the higher score; 0.5 means no separation. For the 5\,s windows of the second set, the human side is the 30\,s excerpt (Udio~32) or the whole track (Suno~v2).}\centering\footnotesize\setlength{\tabcolsep}{5pt}
\begin{tabular*}{\linewidth}{@{\extracolsep{\fill}}lrrrrrrrrrrrrrrr@{}}
\toprule
 & \multicolumn{3}{c}{Generated} & \multicolumn{6}{c}{350 human songs, SONICS format} & \multicolumn{6}{c}{100 human tracks, original format} \\
\cmidrule(lr){2-4}\cmidrule(lr){5-10}\cmidrule(l){11-16}
 & \multicolumn{3}{c}{flagged} & \multicolumn{3}{c}{flagged} & \multicolumn{3}{c}{AUROC} & \multicolumn{3}{c}{flagged} & \multicolumn{3}{c}{AUROC} \\
 & $\alpha$ & $\beta$ & $\gamma$ & $\alpha$ & $\beta$ & $\gamma$ & $\alpha$ & $\beta$ & $\gamma$ & $\alpha$ & $\beta$ & $\gamma$ & $\alpha$ & $\beta$ & $\gamma$ \\
\midrule
\multicolumn{16}{@{}l}{\emph{Udio 32, 33\,s, 223 generated songs}} \\
\quad zeros (released) & 215 & 144 & 91 & 348 & 316 & 292 & 0.27 & 0.43 & 0.27 & 95 & 79 & 61 & 0.30 & 0.45 & 0.42 \\
\quad audio repeated & 4 & 11 & 32 & 1 & 1 & 4 & 0.87 & 0.80 & 0.81 & 20 & 2 & 7 & 0.45 & 0.74 & 0.78 \\
\quad 5\,s windows & 41 & 27 & 7 & 3 & 3 & 1 & 0.90 & 0.85 & 0.92 & 8 & 2 & 4 & 0.79 & 0.81 & 0.73 \\
\addlinespace[2pt]
\multicolumn{16}{@{}l}{\emph{Suno v2, 80\,s, 82 generated songs}} \\
\quad zeros (released) & 45 & 68 & 78 & 12 & 65 & 143 & 0.92 & 0.92 & 0.92 & 21 & 34 & 20 & 0.75 & 0.87 & 0.98 \\
\quad audio repeated & 17 & 6 & 54 & 1 & 0 & 2 & 0.94 & 0.76 & 0.93 & 7 & 3 & 7 & 0.64 & 0.72 & 0.91 \\
\quad 5\,s windows & 55 & 22 & 32 & 1 & 2 & 0 & 0.97 & 0.91 & 0.97 & 4 & 4 & 3 & 0.93 & 0.89 & 0.87 \\
 
\bottomrule
\end{tabular*}
\end{minipage}
\end{minipage}\par\blocksep

\subsection{Ways of scoring without padding}
\label{supp:remedy}

\keepnext
\noindent\begin{minipage}{\textwidth}
\begin{minipage}[t]{491.4pt}\tcap{stab:remedy}{SpecTTTra under five scoring protocols: human excerpts or clips flagged (padding set, songs with vocals and FMA clips pooled) and official SONICS test songs detected. Long songs: the four groups with songs of 105\,s or more. The first three rows use the 120\,s models, the last two the 5\,s models. One crop of the 5\,s model was not run on the 30\,s excerpts.}\centering\footnotesize\setlength{\tabcolsep}{5pt}
\begin{tabular*}{\linewidth}{@{\extracolsep{\fill}}lrrrrrrrrrrrrr@{}}
\toprule
 & \multicolumn{4}{c}{Human excerpts of 30\,s} & \multicolumn{3}{c}{Udio 32 (of 60)} & \multicolumn{3}{c}{Suno v2 (of 60)} & \multicolumn{3}{c}{Long songs (of 240)} \\
\cmidrule(lr){2-5}\cmidrule(lr){6-8}\cmidrule(lr){9-11}\cmidrule(l){12-14}
Protocol & $\alpha$ & $\beta$ & $\gamma$ & $n$ & $\alpha$ & $\beta$ & $\gamma$ & $\alpha$ & $\beta$ & $\gamma$ & $\alpha$ & $\beta$ & $\gamma$ \\
\midrule
Zeros (released) & 389 & 336 & 279 & 400 & 60 & 43 & 23 & 32 & 49 & 58 & 235 & 238 & 240 \\
Audio repeated & 45 & 11 & 16 & 400 & 1 & 2 & 5 & 9 & 4 & 41 & 234 & 237 & 240 \\
Masked normalisation & 47 & 9 & 49 & 400 & 1 & 0 & 10 & 9 & 6 & 51 & 235 & 238 & 240 \\
5\,s model, one crop & -- & -- & -- & -- & 14 & 11 & 4 & 45 & 24 & 25 & 238 & 237 & 239 \\
5\,s model, windows & 22 & 9 & 10 & 399 & 13 & 9 & 5 & 37 & 16 & 17 & 240 & 239 & 240 \\
 
\bottomrule
\end{tabular*}
\end{minipage}
\end{minipage}\par\blocksep

\section{File format}
\label{supp:format}

\subsection{The paired tests for every model}
\label{supp:paired}

\keepnext
\noindent\begin{minipage}{\textwidth}A model counts as moved when the share of human tracks that it flags changes by more than 10 points. This holds for all five models in the length test and for 9 of the 17 models in the format test; SOFIA~G1 moves in both, which gives 13 of the 21 models.\par\vspace{7pt}
\begin{minipage}[t]{491.4pt}\tcap{stab:paired}{The paired tests for all 21 models: human tracks flagged before and after one property of the same recordings is changed. Bold: a change of more than 10 percentage points. $p$: exact McNemar test with Bonferroni correction (over the five models in the length test, and over all conditions that a model scored in the format test). The format test was not run for the 120\,s SpecTTTra models and CLAM. $^\dagger$\,Trained by us.}\centering\footnotesize\setlength{\tabcolsep}{5pt}
\begin{tabular*}{\linewidth}{@{\extracolsep{\fill}}lrrrlrr@{}}
\toprule
 & & \multicolumn{2}{c}{Flagged} & & Change & \\
\cmidrule(lr){3-4}
Model & Tracks & before & after & Condition after & (points) & $p$ \\
\midrule
\multicolumn{7}{@{}l}{\emph{Length test: 30\,s excerpt, repeated (before) against padded with zeros (after)}} \\
SpecTTTra-$\alpha$ 120\,s & 100 & 13 & 97 & zeros in place of repetition & \textbf{$+$84.0} & $<$0.001 \\
SpecTTTra-$\beta$ 120\,s & 100 & 2 & 84 & zeros in place of repetition & \textbf{$+$82.0} & $<$0.001 \\
SpecTTTra-$\gamma$ 120\,s & 100 & 6 & 63 & zeros in place of repetition & \textbf{$+$57.0} & $<$0.001 \\
CLAM & 100 & 20 & 92 & zeros in place of repetition & \textbf{$+$72.0} & $<$0.001 \\
SOFIA G1 & 100 & 31 & 69 & zeros in place of repetition & \textbf{$+$38.0} & $<$0.001 \\
\addlinespace[3pt]
\multicolumn{7}{@{}l}{\emph{Format test: original file (before) against the change of format with the largest effect (after)}} \\
LF-fakeprint, Suno v5 & 408 & 5 & 408 & MP3 32\,kbps, 16\,kHz & \textbf{$+$98.8} & $<$0.001 \\
LF-fakeprint, Suno v5 (aug.) & 408 & 20 & 359 & MP3 32\,kbps, 16\,kHz & \textbf{$+$83.1} & $<$0.001 \\
LF-fakeprint, Suno v3.5 & 408 & 10 & 32 & MP3 32\,kbps & $+$5.4 & 0.002 \\
LF-fakeprint, Suno v3.5 (aug.) & 408 & 5 & 14 & MP3 32\,kbps, 16\,kHz & $+$2.2 & 1.000 \\
LF-fakeprint, Udio & 408 & 15 & 51 & MP3 32\,kbps & $+$8.8 & $<$0.001 \\
LF-fakeprint, Udio (aug.) & 408 & 43 & 92 & MP3 32\,kbps, 16\,kHz & \textbf{$+$12.0} & $<$0.001 \\
Linear fakeprint 16\,kHz (released) & 408 & 0 & 261 & MP3 64\,kbps, 16\,kHz & \textbf{$+$64.0} & $<$0.001 \\
Linear fakeprint 44.1\,kHz$^\dagger$ & 408 & 0 & 0 & AAC 128\,kbps & 0.0 & 1.000 \\
Linear fakeprint 16\,kHz$^\dagger$ & 408 & 2 & 387 & MP3 64\,kbps, 16\,kHz & \textbf{$+$94.4} & $<$0.001 \\
SpecTTTra-$\alpha$ 5\,s & 408 & 33 & 25 & MP3 32\,kbps, 16\,kHz & $-$2.0 & 1.000 \\
SpecTTTra-$\beta$ 5\,s & 408 & 23 & 83 & MP3 32\,kbps & \textbf{$+$14.7} & $<$0.001 \\
SpecTTTra-$\gamma$ 5\,s & 408 & 12 & 18 & MP3 32\,kbps, 16\,kHz & $+$1.5 & 1.000 \\
MusicDET$^\dagger$ & 408 & 35 & 408 & MP3 32\,kbps & \textbf{$+$91.4} & $<$0.001 \\
BAMM CNN, clean & 408 & 0 & 2 & MP3 32\,kbps & $+$0.5 & 1.000 \\
BAMM CNN, broadcast & 408 & 2 & 1 & MP3 32\,kbps & $-$0.2 & 1.000 \\
SOFIA G1 & 100 & 28 & 8 & MP3 32\,kbps & \textbf{$-$20.0} & $<$0.001 \\
Spectrogram CNN & 100 & 3 & 17 & resampled to 16\,kHz & \textbf{$+$14.0} & $<$0.001 \\
 
\bottomrule
\end{tabular*}
\end{minipage}
\end{minipage}\par\blocksep

\noindent\begin{minipage}{\textwidth}
{\centering
\includegraphics[width=\textwidth]{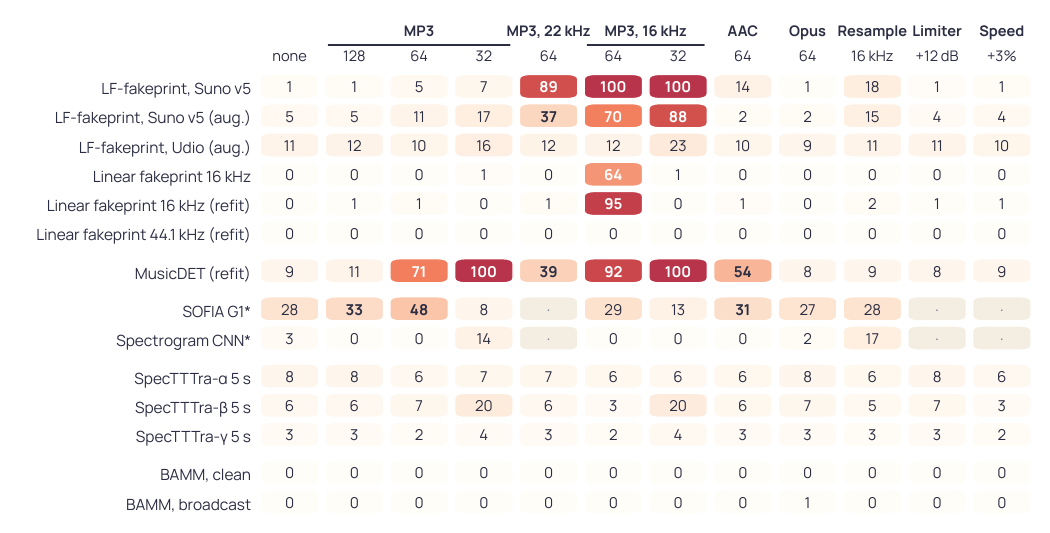}
\par}\fcap{sfig:processing}{Share of human tracks flagged (\%) after each processing chain. Every cell uses the same 408 guaranteed-human tracks; rows marked with an asterisk use a subset of 100 tracks. ``Refit'': trained by us. A dot marks a combination that was not run. The brackets group the chains by codec: under ``MP3'', ``64k, 16\,kHz'' is MP3 at 64\,kbps and a sample rate of 16\,kHz. Gaps separate detector types.}
\end{minipage}\par\blocksep

\subsection{Generated tracks, and format against generator}
\label{supp:formatgen}

\keepnext
\noindent\begin{minipage}{\textwidth}
\begin{minipage}[t]{491.4pt}\tcap{stab:processing_ai}{AI side of the processing set: share of 160 Suno tracks flagged (\%) after each chain. $^\dagger$\,Trained by us.}\centering\footnotesize\setlength{\tabcolsep}{5pt}
\begin{tabular*}{\linewidth}{@{\extracolsep{\fill}}lrrrrrr@{}}
\toprule
 & & MP3 & MP3 & MP3 32k, & AAC & Speed \\
Detector model & Untouched & 128k & 64k & 16\,kHz & 64k & $+3\%$ \\
\midrule
LF-fakeprint, Suno v5 & 94 & 86 & 9 & 100 & 8 & 86 \\
LF-fakeprint, Suno v5 (aug.) & 94 & 84 & 12 & 98 & 8 & 93 \\
Linear fakeprint 44.1 kHz$^\dagger$ & 100 & 100 & 1 & 0 & 13 & 0 \\
Linear fakeprint 16 kHz (released) & 84 & 83 & 64 & 88 & 78 & 0 \\
MusicDET flow$^\dagger$ & 7 & 8 & 82 & 100 & 76 & 6 \\
BAMM CNN, clean & 4 & 6 & 8 & 1 & 2 & 4 \\
SpecTTTra-$\alpha$ 5 s & 6 & 6 & 4 & 2 & 2 & 12 \\
 
\bottomrule
\end{tabular*}
\end{minipage}
\end{minipage}\par\blocksep

\noindent\begin{minipage}{\textwidth}
\begin{minipage}[t]{491.4pt}\tcap{stab:format}{File format against generator. ``32k'' and ``64k'' are MP3 at 32 and 64\,kbps with a sample rate of 16\,kHz, close to the format in which SONICS and MagnaTagATune (MTAT) are distributed. Tracks per column: 750; 1,200; 160; 160; 408; 408; 408; 764. $^\dagger$\,Trained by us.}\centering\footnotesize\setlength{\tabcolsep}{5pt}
\begin{tabular*}{\linewidth}{@{\extracolsep{\fill}}lrrrrrrrr@{}}
\toprule
 & \multicolumn{4}{c}{AI tracks flagged (\%)} & \multicolumn{4}{c}{Human tracks flagged (\%)} \\
\cmidrule(lr){2-5}\cmidrule(l){6-9}
 & SONICS & \multicolumn{3}{c}{Own Suno} & \multicolumn{3}{c}{Processing set} & MTAT \\
\cmidrule(lr){3-5}\cmidrule(lr){6-8}
Detector model & Suno clips & original & 32k & 64k & original & 32k & 64k & original \\
\midrule
MusicDET flow$^\dagger$ & 87.6 & 4.7 & 100.0 & 93.8 & 8.6 & 100.0 & 91.7 & 94.9 \\
LF-fakeprint, Suno v5 & 100.0 & 95.8 & 100.0 & 100.0 & 1.2 & 100.0 & 100.0 & 99.9 \\
Linear fakeprint 16 kHz (released) & 100.0 & 87.2 & 87.5 & 100.0 & 0.0 & 0.7 & 64.0 & 32.5 \\
Linear fakeprint 16 kHz$^\dagger$ & 100.0 & 0.0 & 0.0 & 99.4 & 0.5 & 0.0 & 94.9 & 62.4 \\
SpecTTTra-$\alpha$ 5 s & 88.8 & 9.5 & 1.9 & 4.4 & 8.1 & 6.1 & 6.4 & 4.5 \\
BAMM CNN, clean & 99.9 & 1.5 & 0.6 & 4.4 & 0.0 & 0.0 & 0.0 & 0.0 \\
 
\bottomrule
\end{tabular*}
\end{minipage}
\end{minipage}\par\blocksep

\subsection{The low-pass test}
\label{supp:lowpass}

\keepnext
\noindent\begin{minipage}{\textwidth}
\begin{minipage}[t]{491.4pt}\tcap{stab:lowpass}{The low-pass test. The linear fakeprint model that was trained on files as distributed scores the 408 human tracks of the processing set. The low-pass rows apply a steep FIR filter to the decoded audio and no lossy encoding; the mono row is a downmix without filter or codec. In the last block every file is an MP3 at 16\,kHz. ``Cutoff'' is the median frequency at which the average spectrum of the input ends; the model reads every file at 16\,kHz, so the spectrum of an untouched file ends below the Nyquist frequency of 8\,kHz. Exact 95\% intervals are within $\pm$4.9 points.}\centering\footnotesize\setlength{\tabcolsep}{5pt}
\begin{tabular}{@{}lcrrr@{}}
\toprule
 & Lossy & Cutoff & \multicolumn{2}{c}{Flagged} \\
\cmidrule(l){4-5}
Input (408 human tracks) & encoder & (kHz) & tracks & \% \\
\midrule
Untouched & no & 7.7 & 1 & 0.2 \\
Mono downmix & no & 7.7 & 2 & 0.5 \\
Low-pass at 7.6\,kHz & no & 7.6 & 2 & 0.5 \\
Low-pass at 7.3\,kHz & no & 7.3 & 307 & 75.2 \\
Low-pass at 7.0\,kHz & no & 7.0 & 292 & 71.6 \\
Low-pass at 6.5\,kHz & no & 6.5 & 176 & 43.1 \\
Low-pass at 5.5\,kHz & no & 5.5 & 6 & 1.5 \\
\addlinespace[2pt]
Mono MP3 64k at 16\,kHz & yes & 7.3 & 348 & 85.3 \\
Mono MP3 32k at 16\,kHz, cutoff set to 5.5\,kHz & yes & 5.6 & 4 & 1.0 \\
Mono MP3 32k at 16\,kHz (SONICS format) & yes & 7.3 & 316 & 77.5 \\
Stereo MP3 64k at 16\,kHz & yes & 7.3 & 310 & 76.0 \\
Stereo MP3 32k at 16\,kHz & yes & 5.5 & 2 & 0.5 \\
 
\bottomrule
\end{tabular}
\end{minipage}
\end{minipage}\par\blocksep

\noindent\begin{minipage}{\textwidth}
\begin{minipage}[t]{491.4pt}\tcap{stab:lowpass_released}{Human tracks flagged, out of 408, by the fakeprint models of the audit after a steep FIR low-pass without any lossy encoder, after a mono downmix, and after two mono MP3 encodings at 16\,kHz. S5, S3.5, U: LF-fakeprint models for Suno~v5, Suno~v3.5 and Udio; ``a'': trained with augmentation.}\centering\footnotesize\setlength{\tabcolsep}{5pt}
\begin{tabular*}{\linewidth}{@{\extracolsep{\fill}}lrrrrrrrrr@{}}
\toprule
 & \multicolumn{6}{c}{Released LF-fakeprint} & Released & \multicolumn{2}{c}{Trained by us} \\
\cmidrule(lr){2-7}\cmidrule(l){9-10}
Input (408 human tracks) & S5 & S5a & S3.5 & S3.5a & U & Ua & linear 16k & 44.1k & 16k \\
\midrule
Untouched & 5 & 20 & 10 & 5 & 15 & 43 & 0 & 0 & 2 \\
Low-pass 7.6\,kHz & 408 & 297 & 10 & 6 & 16 & 43 & 2 & 0 & 2 \\
Low-pass 7.3\,kHz & 408 & 238 & 10 & 6 & 16 & 43 & 206 & 0 & 386 \\
Low-pass 7.0\,kHz & 408 & 176 & 10 & 6 & 16 & 43 & 182 & 0 & 367 \\
Low-pass 6.5\,kHz & 408 & 306 & 7 & 8 & 9 & 55 & 81 & 0 & 129 \\
Low-pass 5.5\,kHz & 408 & 402 & 7 & 16 & 12 & 80 & 5 & 0 & 0 \\
Mono downmix & 6 & 19 & 10 & 5 & 15 & 43 & 1 & 0 & 4 \\
\addlinespace[2pt]
Mono MP3 64k & 406 & 282 & 9 & 6 & 15 & 48 & 284 & 0 & 393 \\
Mono MP3 32k, cutoff 5.5\,kHz & 408 & 385 & 12 & 16 & 16 & 81 & 1 & 0 & 0 \\
 
\bottomrule
\end{tabular*}
\end{minipage}
\end{minipage}\par\blocksep

\subsection{Format matching}
\label{supp:eq}

\keepnext
\noindent\begin{minipage}{\textwidth}
\begin{minipage}[t]{491.4pt}\tcap{stab:eq}{Format matching. Two linear fakeprint models are trained on the same 2,499 tracks (FMA against SONICS), which are disjoint from the audit sample. ``As distributed'' trains and scores on the files as they are. ``Format-matched'' passes every file through one chain before training and before scoring: downmix to mono, resampling to 16\,kHz and MP3 encoding at 32\,kbps. Each row names the history of the file before it reaches the detector; ``stereo'' and ``mono'' are the channel counts of that encoding. ``Cutoff'' is the median frequency at which the average spectrum of the input ends (\cref{supp:eq}). Exact 95\% intervals are within $\pm$7.4 points.}\centering\footnotesize\setlength{\tabcolsep}{5pt}
\begin{tabular*}{\linewidth}{@{\extracolsep{\fill}}lrrrr@{}}
\toprule
 & & Cutoff & \multicolumn{2}{c}{Flagged (\%)} \\
\cmidrule(l){4-5}
Input & Tracks & (kHz) & As distributed & Format-matched \\
\midrule
Human, untouched & 408 & 7.7 & 0.2 & 5.1 \\
Human, MP3 64k & 150 & 7.7 & 1.3 & 0.0 \\
Human, AAC 64k & 150 & 7.7 & 0.0 & 0.7 \\
Human, stereo MP3 32k at 16 kHz & 408 & 5.5 & 0.5 & 0.0 \\
Human, stereo MP3 64k at 16 kHz & 408 & 7.3 & 76.0 & 4.2 \\
Human, mono MP3 32k at 16 kHz & 408 & 7.3 & 77.5 & 3.7 \\
Human, MagnaTagATune & 300 & 7.3 & 50.3 & 0.7 \\
\addlinespace[2pt]
SONICS clips, Suno (three groups) & 300 & 7.3 & 100.0 & 100.0 \\
SONICS clips, Udio (two groups) & 200 & 7.3 & 100.0 & 82.5 \\
\addlinespace[2pt]
Own Suno, untouched & 160 & 7.8 & 31.2 & 72.5 \\
Own Suno, stereo MP3 32k at 16 kHz & 160 & 5.5 & 15.6 & 18.1 \\
Own Suno, stereo MP3 64k at 16 kHz & 160 & 7.3 & 98.8 & 74.4 \\
Own Suno, mono MP3 32k at 16 kHz & 160 & 7.3 & 98.8 & 71.9 \\
 
\bottomrule
\end{tabular*}
\end{minipage}
\end{minipage}\par\blocksep

\noindent\begin{minipage}{\textwidth}
\begin{minipage}[t]{491.4pt}\tcap{stab:eq_matched}{The two models at a matched false-positive rate. The threshold is set on a random half of the human tracks, either with all seven encoding histories or with the untouched files only, and applied to the other half (``Human FPR'') and to the AI tracks; all histories of a track stay in the same half. Values are means over 500 random splits. ``Own Suno'' is the 160 untouched Suno tracks.}\centering\footnotesize\setlength{\tabcolsep}{5pt}
\begin{tabular*}{\linewidth}{@{\extracolsep{\fill}}lrlrrrr@{}}
\toprule
 & Target & & Human & \multicolumn{3}{c}{Detected (\%)} \\
\cmidrule(l){5-7}
Human tracks used & FPR (\%) & Model & FPR (\%) & SONICS Suno & SONICS Udio & Own Suno \\
\midrule
All seven histories & 1 & As distributed & 1.1 & 98.1 & 10.8 & 0.0 \\
 & 1 & Format-matched & 1.1 & 99.7 & 69.3 & 63.5 \\
 & 5 & As distributed & 5.1 & 100.0 & 83.2 & 0.0 \\
 & 5 & Format-matched & 5.1 & 100.0 & 89.2 & 79.8 \\
\addlinespace[2pt]
Untouched files only & 1 & As distributed & 1.5 & 100.0 & 100.0 & 66.8 \\
 & 1 & Format-matched & 1.5 & 99.3 & 58.3 & 52.0 \\
 & 5 & As distributed & 5.5 & 100.0 & 100.0 & 89.9 \\
 & 5 & Format-matched & 5.4 & 99.9 & 81.8 & 72.7 \\
 
\bottomrule
\end{tabular*}
\end{minipage}
\end{minipage}\par\blocksep

\subsection{Robustness of the MusicDET result}
\label{supp:md}

\keepnext
\noindent\begin{minipage}{\textwidth}
\begin{minipage}[t]{491.4pt}\tcap{stab:mdsens}{The MusicDET model that we trained, on the 408 human tracks of the processing set, for several thresholds and without a threshold.}\centering\footnotesize\setlength{\tabcolsep}{5pt}
\begin{tabular*}{\linewidth}{@{\extracolsep{\fill}}lrrrrr@{}}
\toprule
 & Flagged (\%) at 95th percentile & at 90th & at 99th & NLL higher than & AUROC against \\
Chain & [bootstrap interval] & (\%) & (\%) & untouched (\%) & untouched \\
\midrule
Untouched & 8.6 [6.1, 13.2] & 14.5 & 1.2 & n/a & n/a \\
MP3 128k & 10.5 [5.6, 15.0] & 17.2 & 1.5 & 90.2 & 0.55 \\
MP3 64k & 70.8 [49.3, 78.7] & 82.4 & 15.7 & 100.0 & 0.90 \\
MP3 32k & 100.0 [100.0, 100.0] & 100.0 & 100.0 & 100.0 & 1.00 \\
MP3 64k, 16\,kHz & 91.7 [40.7, 99.3] & 99.8 & 7.1 & 99.5 & 0.94 \\
MP3 32k, 16\,kHz & 100.0 [100.0, 100.0] & 100.0 & 100.0 & 100.0 & 1.00 \\
AAC 64k & 54.2 [32.4, 67.6] & 71.3 & 9.3 & 98.3 & 0.85 \\
Opus 64k & 8.1 [4.7, 12.3] & 13.5 & 1.5 & 70.6 & 0.54 \\
Resample 16\,kHz & 8.8 [6.1, 12.5] & 14.0 & 1.2 & 48.8 & 0.50 \\
 
\bottomrule
\end{tabular*}
\end{minipage}
\end{minipage}\par\blocksep

\noindent\begin{minipage}{\textwidth}
\begin{minipage}[t]{491.4pt}\tcap{stab:mdrun2}{The two training runs of the MusicDET model that we trained on the 408 human tracks of the processing set. Each run uses the 95th percentile of its own validation tracks as its threshold.}\centering\footnotesize\setlength{\tabcolsep}{5pt}
\begin{tabular*}{\linewidth}{@{\extracolsep{\fill}}lrrrr@{}}
\toprule
 & \multicolumn{2}{c}{Flagged (\%)} & \multicolumn{2}{c}{Second run, without a threshold} \\
\cmidrule(lr){2-3}\cmidrule(l){4-5}
Chain & first run & second run & NLL higher than untouched (\%) & AUROC against untouched \\
\midrule
Untouched & 8.6 & 9.3 & n/a & n/a \\
MP3 128k & 10.5 & 10.3 & 90.9 & 0.55 \\
MP3 64k & 70.8 & 70.6 & 99.8 & 0.89 \\
MP3 32k & 100.0 & 100.0 & 100.0 & 1.00 \\
AAC 64k & 54.2 & 49.5 & 99.0 & 0.84 \\
Opus 64k & 8.1 & 7.8 & 66.4 & 0.54 \\
Resample 16 kHz & 8.8 & 9.6 & 60.3 & 0.50 \\
 
\bottomrule
\end{tabular*}
\end{minipage}
\end{minipage}\par\blocksep

\noindent\begin{minipage}{\textwidth}
\begin{minipage}[t]{491.4pt}\tcap{stab:encoder}{MP3 encoding with two encoder implementations at the source sample rate. ``None'' is the untouched file. $^\dagger$\,Trained by us.}\centering\footnotesize\setlength{\tabcolsep}{5pt}
\begin{tabular*}{\linewidth}{@{\extracolsep{\fill}}lrrrrrrrrrr@{}}
\toprule
 & \multicolumn{5}{c}{408 human tracks flagged (\%)} & \multicolumn{5}{c}{160 Suno tracks flagged (\%)} \\
\cmidrule(lr){2-6}\cmidrule(l){7-11}
 & & \multicolumn{2}{c}{64\,kbps} & \multicolumn{2}{c}{32\,kbps} & & \multicolumn{2}{c}{64\,kbps} & \multicolumn{2}{c}{32\,kbps} \\
\cmidrule(lr){3-4}\cmidrule(lr){5-6}\cmidrule(lr){8-9}\cmidrule(l){10-11}
Detector model & None & LAME & Shine & LAME & Shine & None & LAME & Shine & LAME & Shine \\
\midrule
MusicDET flow$^\dagger$ & 8.6 & 70.8 & 96.3 & 100.0 & 100.0 & 6.9 & 82.5 & 96.2 & 100.0 & 100.0 \\
LF-fakeprint, Suno v5 & 1.2 & 5.4 & 8.1 & 7.4 & 2.7 & 93.8 & 8.8 & 3.8 & 2.5 & 0.6 \\
LF-fakeprint, Suno v5 (aug.) & 4.9 & 10.8 & 3.7 & 17.2 & 8.8 & 93.8 & 11.9 & 2.5 & 21.9 & 12.5 \\
Linear fakeprint 44.1 kHz$^\dagger$ & 0.0 & 0.0 & 0.0 & 0.0 & 0.0 & 100.0 & 0.6 & 0.0 & 0.0 & 0.0 \\
 
\bottomrule
\end{tabular*}
\end{minipage}
\end{minipage}\par\blocksep

\ifarxiv\section{Release and reproduction}\else\section{Archive and reproduction}\fi
\label{supp:archive}

\ifarxiv The scores and the code will be released with the paper. The release contains no audio and has these parts.\else The archive contains no audio.\fi{}

{\sloppy
\begin{itemize}
  \item \texttt{reproduce.py} rebuilds every result table and figure from the per-track scores, without running a detector, and compares the rebuilt tables with those in \texttt{tables/}.
  \item \texttt{runs/} and \texttt{data/} hold the per-track outputs of every model and the track lists of every test set.
  \item \texttt{tables/} has one CSV file for every analysis, \texttt{figures/} the figures, and \texttt{analysis/} the scripts that compute both.
  \item \texttt{scoring/} has the code that ran the detectors; it needs the audio and the released models, which are not included.
  \item \texttt{README.txt} describes every folder and maps each table file to the table that uses it.
\end{itemize}}

\end{document}